\documentclass{cernrep} 
\usepackage[T1]{fontenc}
\usepackage[bookmarks, colorlinks=true, linktoc=page, pdftex, linkcolor=black, citecolor=black, urlcolor=blue]{hyperref}
\usepackage{fancyhdr}
\fancyhfoffset{4 mm}
\fancypagestyle{ARTICLE}{%
\fancyhf{} 
\lhead{\hfill CERN Accelerator School Proceedings ---
{\it RF for Accelerators} ---  Berlin, Germany,  2023\hfill}
\lfoot{\hspace{3 mm} Available online at \url{https://cas.web.cern.ch/previous-schools}}
\rfoot{\thepage\hspace*{3mm}}

}
\fancypagestyle{ARTTITLE}{%
\fancyhf{}
\lhead{\hfill CERN Accelerator School Proceedings ---
{\it RF for Accelerators} ---  Berlin, Germany,  2023\hfill}
\lfoot{\hspace{3 mm} Available online at \url{https://cas.web.cern.ch/previous-schools}}
\rfoot{\thepage\hspace*{3mm}}

}

\usepackage{varwidth}
\usepackage{xcolor}
\usepackage{subcaption}
\usepackage{caption}
\def\unsty{\ \mathrm}

\begin{document}
\title{Beam Loading}
 
\author {H. Damerau}

\institute{CERN, Geneva, Switzerland}

\begin{abstract}

Radio-frequency (RF) systems in particle accelerators are usually designed to transfer energy to the beam or to define its longitudinal structure. However, charged particles passing through an RF cavity induce a voltage which acts back on themselves and on subsequent particles. The additional contribution of the beam to the cavity voltage moreover changes the effective properties of the RF system and is generally referred to as beam loading. The fundamental theorem of beam loading is introduced to derive the effect of a single bunch passage through an RF cavity. The choice of the cavity parameters, notably shunt impedance divided by quality factor, plays an important role to reduce the beam induced voltage. Extending the single bunch case to the periodic passage of bunches allows calculating the steady state cavity detuning due to beam loading for a continuous bunch pattern. Special emphasis is given to the~partially filled ring, with gaps in the filling pattern, which is the most common case of transient beam loading in electron and hadron synchrotrons. 

\end{abstract}


\maketitle 
\thispagestyle{ARTTITLE}
\section{Introduction}

The interaction of a charged particle beam and an accelerating cavity is bidirectional. While the RF power amplifier driving the cavity generates an electrical field to change the beam energy, the charged particles also induce a voltage which modifies the field in the cavity. This does not only modify the total voltage acting on the beam, but also the properties of the cavity with respect to the coupling to its RF power source. As the beam represents an additional load to the cavity, this phenomenon is referred to as beam loading. It has been studied extensively when beam intensities became high enough so that their induced voltage could not be neglected anymore with respect to the voltages generated by the amplifier~\cite{robinson1956,wilson1974,wilson1978,wilson1982,wilson1994,boussard1987,boussard1995,garoby1992}.

Based on the passage of a charge through an RF cavity, the fundamental theorem of beam loading is introduced. It explains that a charged particle experiences half of its own induced voltage in a resonant structure. Following a single passage, the derivation is extended to an infinite number of bunches with periodic spacing passing through a cavity. Such a steady state condition is reached in linear accelerators with long pulses or in synchrotrons. To maximize the power flow from RF generator to beam, it is shown that the beam induced voltage can be compensated by detuning the cavity and therefore
modifying its coupling to the generator. Since most high-intensity synchrotrons are operated using filling patterns with gaps in the longitudinal beam structure, special emphasis is given to this particular case. In high-intensity hadron colliders advanced detuning schemes are applied to control beam loading and reduce the constraints on RF power, which are also described.

\section{Cavity impedance}

\begin{figure}[htb]
	\centering
	\includegraphics[width=0.3\linewidth]{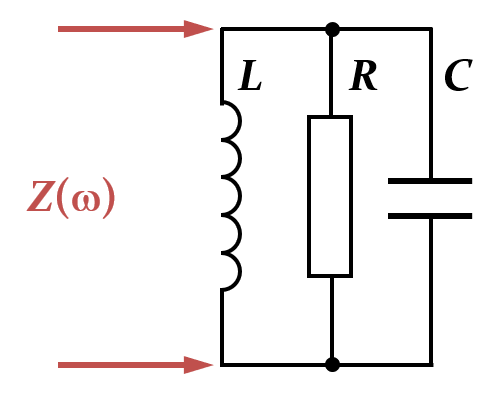}
	\caption{Lumped element representation of one resonance of an RF cavity.}
	\label{fig:LumpedElementCavityResonance}
\end{figure}

The fundamental mode of an RF cavity is described by a resonant circuit with a certain frequency and shunt impedance as shown in Fig.~\ref{fig:LumpedElementCavityResonance}.
The passage of charged particles induces voltage at this mode, as well as at higher-order modes (HOMs). Each of these HOMs of the cavity can also be represented by the~same circuit of lumped elements, with its own resonant frequency, shunt impedance and quality factor. In the following, only the beam-induced voltage at the fundamental resonance is considered.

The impedance of the parallel circuit of resistance, $R$, inductance, $L$, and capacitance, $C$, is written as
\begin{equation}
    \frac{1}{Z(\omega)} = \frac{1}{R} + \frac{1}{i \omega L} + i \omega C \, ,
    \label{eqn:lumpedElementResonanceImpedance}
\end{equation}
which resonates at the frequency where the impedance of inductance and capacitance compensate, 
\begin{equation*}
    \omega_0 = \frac{1}{\sqrt{LC}} \, .
\end{equation*}
At the resonance frequency, $\omega_0$, the impedance becomes purely resistive, $Z(\omega_0) = R$, and equal to the~shunt impedance of the mode.

A quality factor, $Q$, can be defined for any resonant system by $2 \pi$ times the ratio of stored energy $E$ and the energy lost during one period of the oscillation, $E_\mathrm{loss} = P T_0 = 2 \pi P / \omega_0$:
\begin{equation}
    Q = 2 \pi \frac{\text{Stored energy}}{\text{Energy lost per oscillation period}} = \omega_0 \frac{\text{Stored energy}}{\text{Average power loss}} = \frac{\omega_0 E}{P} \, .
\end{equation}
The average power lost by the system is given by $P$. In this parallel resonant circuit the energy oscillates between both reactive elements. Once per oscillation period the energy is entirely stored in the~capacitance
and once entirely in the inductance
\begin{equation}
    E = \frac{1}{2} C \hat{V}^2 = \frac{1}{2} L \hat{I}^2 \, ,
\end{equation}
where $\hat{V}$ is the maximum voltage when no current flows through the inductance, and $\hat{I}$ is the maximum current with no voltage across the cavity. The quality factor can hence be expressed in terms of the~lumped elements according to
\begin{equation}
    Q = \omega_0 RC = \frac{R}{\omega_0 L} \, .
    \label{eqn:cavityQualityFactorRelations}
\end{equation}
Combined with Eq.~(\ref{eqn:lumpedElementResonanceImpedance}) the resonator impedance
\begin{equation}
    Z(\omega) = \frac{R}{1+iQ \left(\cfrac{\omega^2 - \omega_0^2}{\omega \omega_0} \right)} \simeq  \frac{R}{1 + 2iQ \frac{\Delta \omega}{\omega_0}} \hspace{1em} \mathrm{with} \hspace{1em} \Delta \omega = \omega - \omega_0 
    \label{eqn:resonanceImpedanceInResonanceFrequencyAndGeometryFactor}
\end{equation}
is written employing the convenient resonator parameters $\omega_0$, $R$ and $Q$.
The approximation applies at frequencies close to the cavity resonance, $\Delta \omega/\omega_0 \ll 1$.

\section{Passage of a single charge through an RF cavity}
\label{sec:PassageParticleChargeThroughCavity}

\begin{figure}[htb]
	\centering
	\includegraphics[width=0.28\linewidth]{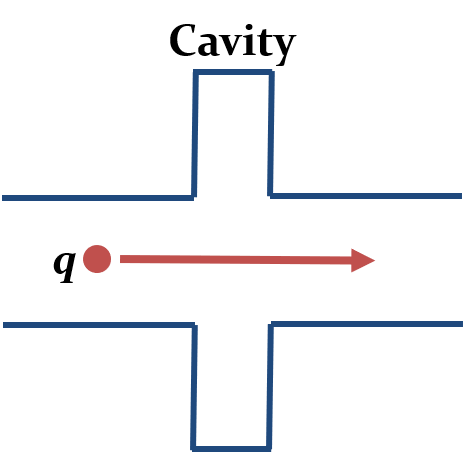} \hspace*{3em}
	\includegraphics[width=0.4\linewidth]{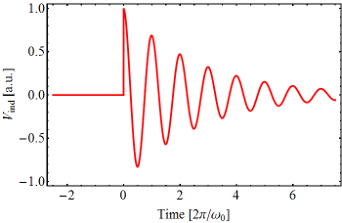}
	\caption{Charge passing through an RF cavity (left) and resulting beam induced voltage (right).}
	\label{fig:CavitySketchesWithChargePassingThrough}
\end{figure}

When a charge, $q$, travels through a cavity at the speed of light with a gap which is short with respect to the~RF wavelength (Fig.~\ref{fig:CavitySketchesWithChargePassingThrough}),
it only interacts with the electric field of the cavity in first order approximation. In the instant of the passage the resonator behaves like a capacitor, $C$, which is charged since
\begin{equation}
    q = V_{\mathrm{b}0} C \, .
    \label{eqn:chargeVoltageCapacity}
\end{equation}
The beam induced voltage at the cavity gap is $V_{\mathrm{b}0}$. Combining Eq.~(\ref{eqn:chargeVoltageCapacity}) with Eq.~(\ref{eqn:cavityQualityFactorRelations}) results in a voltage induced at the instant of passage of the charge:
\begin{equation}
    V_{\mathrm{b}0} = \left( \frac{R}{Q} \right) \omega_0  q \, .
    \label{eqn:beamInducedVoltageChargePassage}
\end{equation}

Assuming a damped oscillator, the energy deposited by the beam in the cavity resonance decays according to the differential equation
\begin{equation}
    -\frac{dE}{dt} = 2 \xi E = P
    \label{eqn:energyDecayDifferentialEquation}
\end{equation}
with a damping factor of
\begin{equation*}
    \xi = \frac{P}{2E} = \frac{\omega_0}{2 Q} \, .
\end{equation*}
The additional factor of two is conveniently introduced as the energy in the resonator decays proportional to the square of the voltage and fields. Solving Eq.~(\ref{eqn:energyDecayDifferentialEquation}) with an exponential approach leads to the time dependent energy decay according to
\begin{equation*}
    E(t) = E_0 e^{-\omega_0 t/Q} \, .
\end{equation*}
The time constant of the energy decay is $T_\mathrm{f,E} = Q/\omega_0$. It is half the value
of the time constant for the~voltage decay $T_\mathrm{f,V} = 2Q/\omega_0$.

\section{Fundamental theorem of beam loading}

With the voltage induced by a charged particle passing through a cavity, energy is left behind. It must have been transferred from the passing particle to the cavity. The particle must therefore be impacted by its own induced voltage. The fundamental theorem of beam loading states that the particle experiences half of its own induced voltage.

\begin{figure}[htb]
	\centering
    \begin{subfigure}{0.45\textwidth}
        \includegraphics[width=\textwidth]{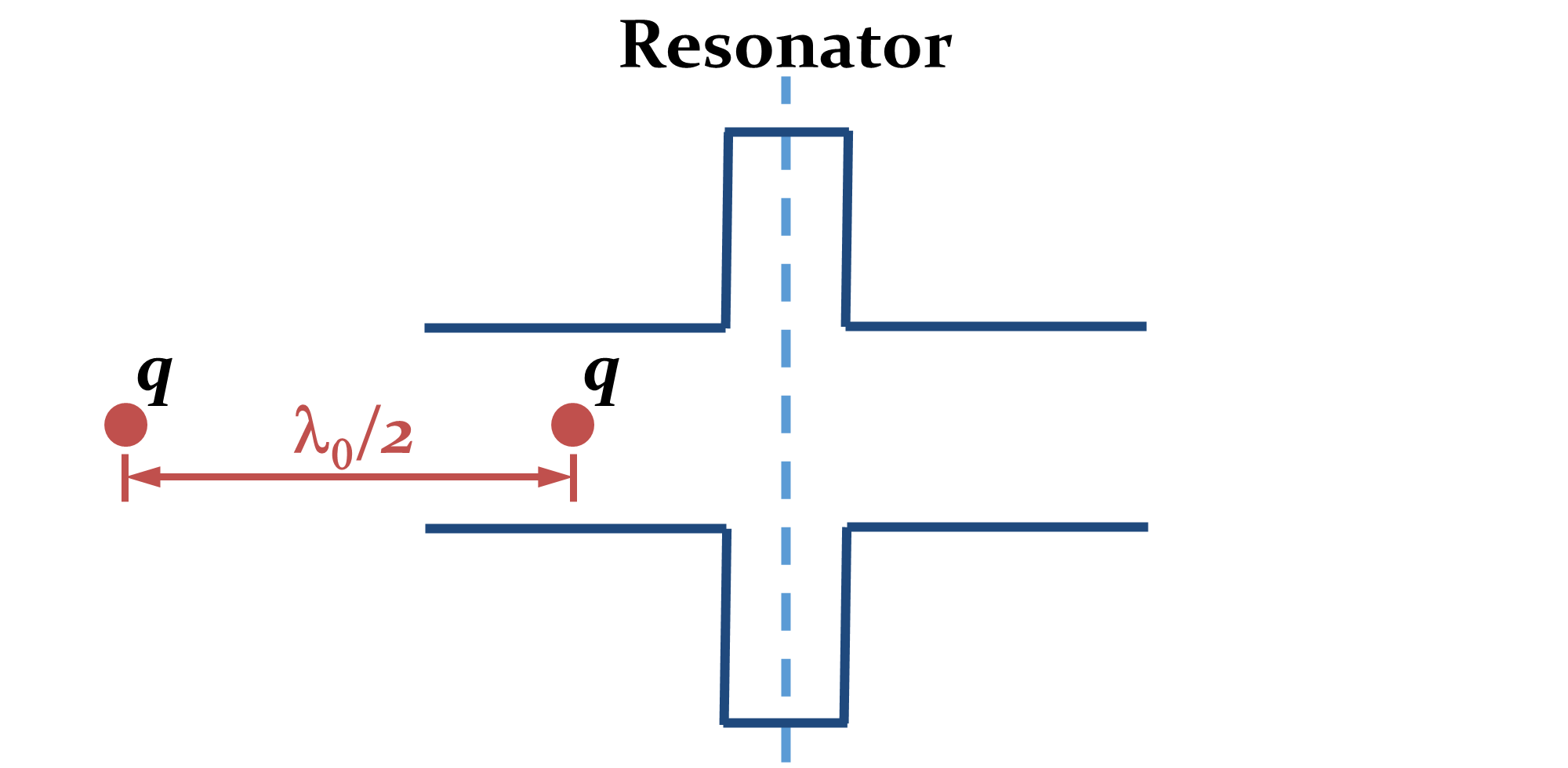}
        \caption{}
        \label{fig:BeamLoadingTheoremCroppeda}
    \end{subfigure}
    \begin{subfigure}{0.45\textwidth}
        \includegraphics[width=\textwidth]{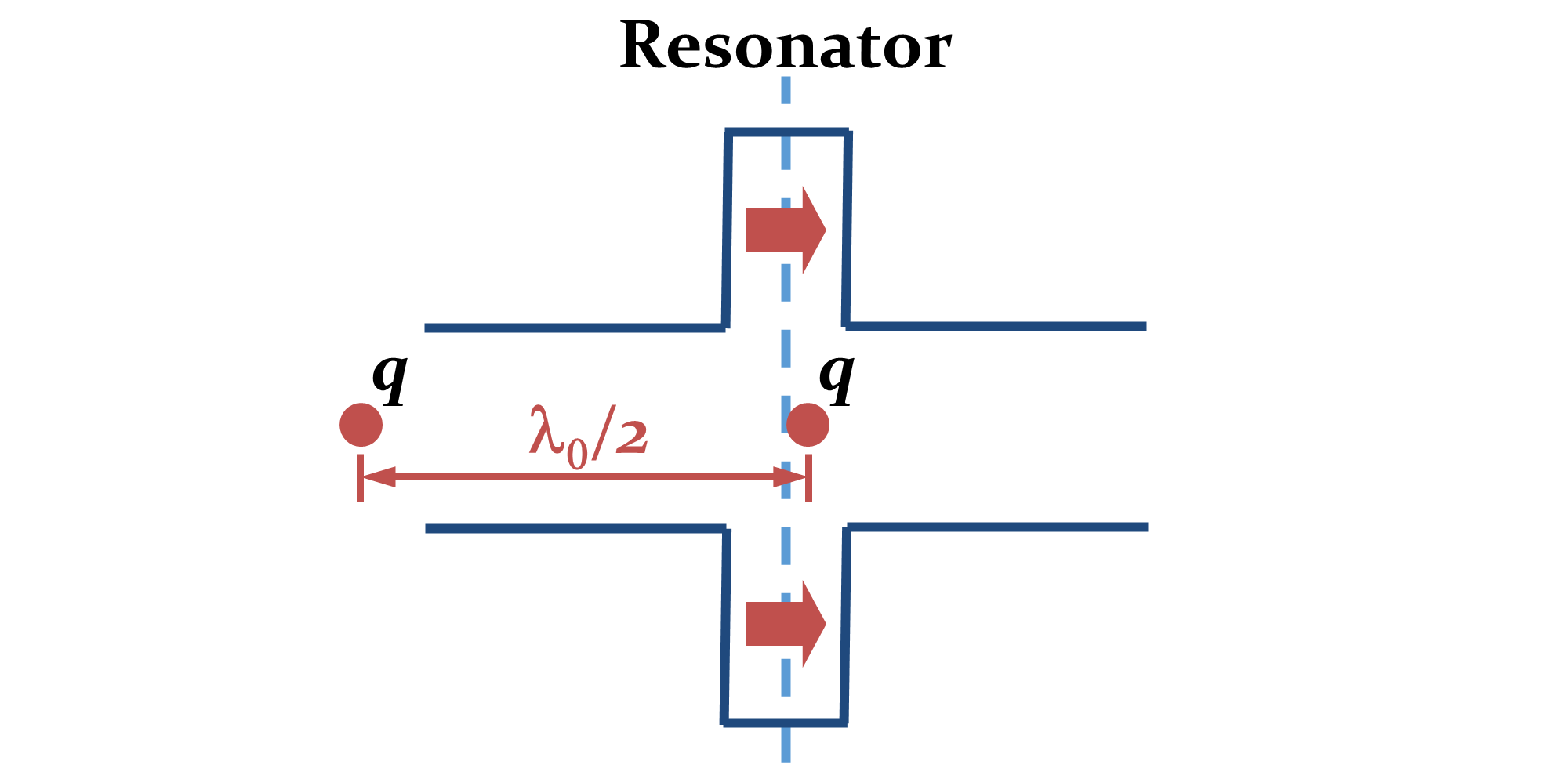}
        \caption{}
        \label{fig:BeamLoadingTheoremCroppedb}
    \end{subfigure}
    \begin{subfigure}{0.45\textwidth}
        \includegraphics[width=\textwidth]{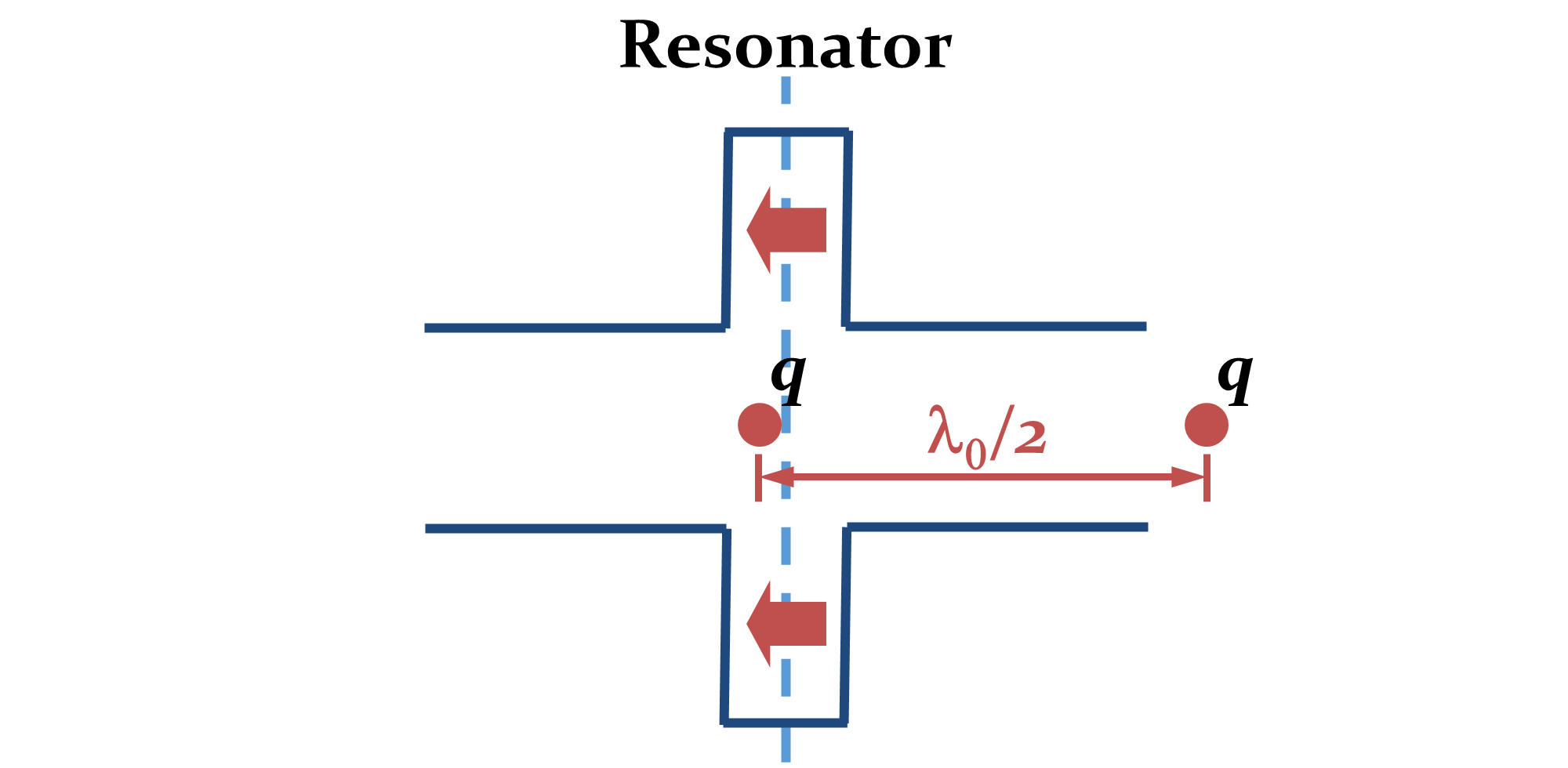}
        \caption{}
        \label{fig:BeamLoadingTheoremCroppedc}
    \end{subfigure}
    \begin{subfigure}{0.45\textwidth}
        \includegraphics[width=\textwidth]{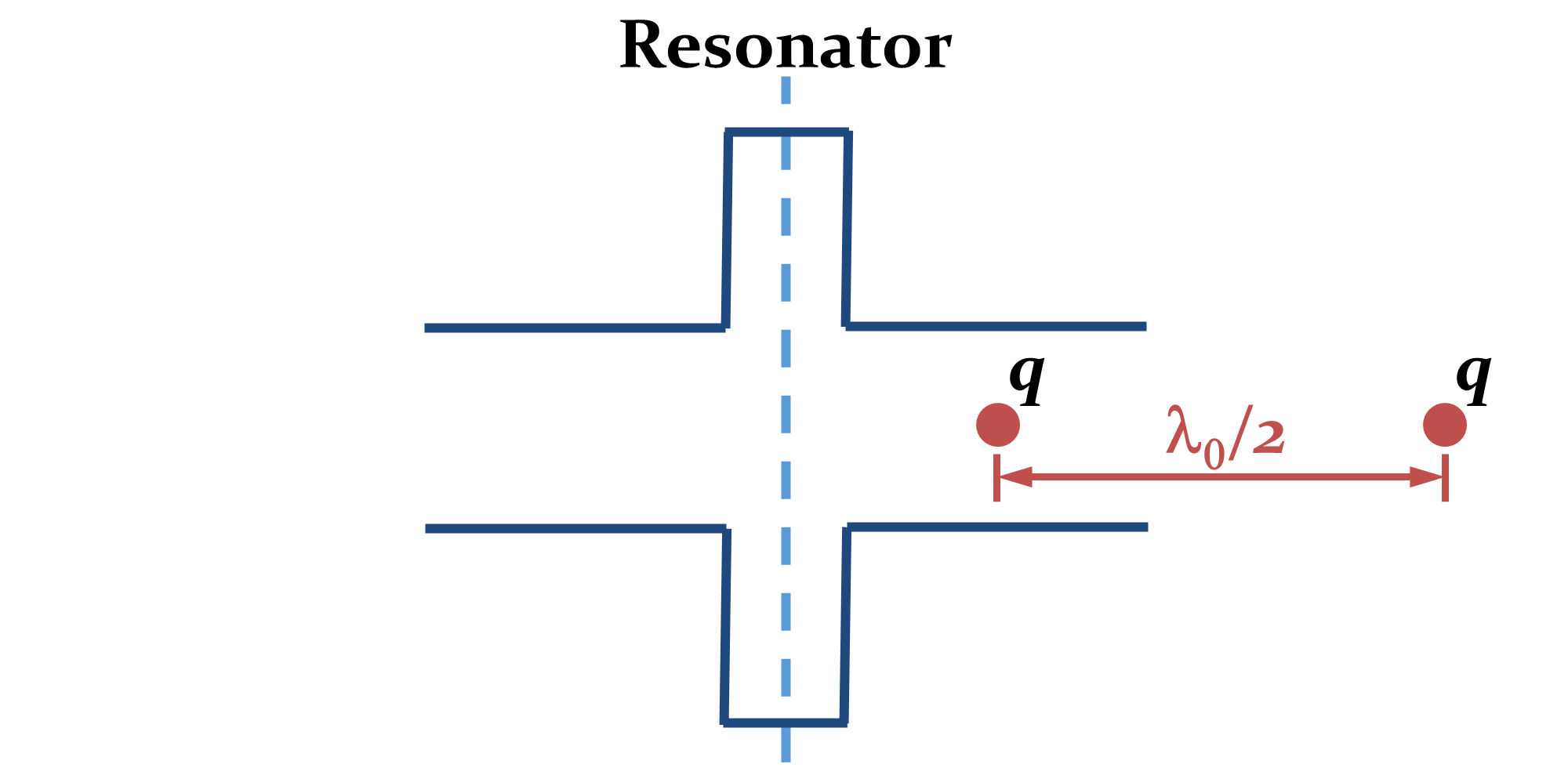}
        \caption{}
        \label{fig:BeamLoadingTheoremCroppedd}
    \end{subfigure}
	\caption{Sequence of two equal charges passing through a cavity resonator (from left to right) at a distance of half the RF wavelength of the resonance frequency.}
	\label{fig:CavitySketchesBeamLoadingTheoremProof}
\end{figure}

This can be illustrated by the thought experiment sketched in Fig.~\ref{fig:CavitySketchesBeamLoadingTheoremProof},
which only relies on the~principles of energy conservation and superposition of fields~\cite{boussard1987,boussard1995}. Two equal charges are passing through a cavity resonator at the speed of light. Their distance corresponds exactly to half of the wavelength of the resonance frequency, $\lambda_0/2 = \pi c / \omega_0$. Before the passage of the first charge~(Fig.~\ref{fig:BeamLoadingTheoremCroppeda}) both energy, $E$, and gap voltage, $V_\mathrm{c}$, are zero. Following the passage of the first charge an energy of $\Delta E_1 = r \cdot qV_{\mathrm{q}1}$ has been deposited in the resonator. The factor $r$, in the range of zero to one, gives the fraction of the voltage $V_\mathrm{c} = V_{\mathrm{q}1}$ affecting the charge inducing it~(Fig.~\ref{fig:BeamLoadingTheoremCroppedb}).

By the time the second charge reaches the cavity~(Fig.~\ref{fig:BeamLoadingTheoremCroppedc}), the polarity of the gap voltage has inverted, $V_\mathrm{c} = -V_{\mathrm{q}1}$, while the energy in the ideal, lossless resonator has not changed, $E = r qV_{\mathrm{q}1}$. The~second charge is affected by the voltage left behind by the first. During the passage of the resonator it also deposits an energy of $r q V_\mathrm{q2}$. These effects together mean that its energy change
is $\Delta E_2 = - qV_{\mathrm{q}1} + r \cdot qV_{\mathrm{q}2}$.

As both charges are equal the beam induced voltages of both charges are identical and the cavity voltage must be zero again, $V_\mathrm{c} = -V_{\mathrm{q}1} + V_{\mathrm{q}2} = 0$, which implies that also no energy has been left behind in the cavity~(Fig.~\ref{fig:BeamLoadingTheoremCroppedd}):
\begin{equation*}
    \Delta E_1 + \Delta E_2 = 0 \hspace{1em} \longrightarrow \hspace{1em} r \cdot qV_{\mathrm{q}1} - qV_{\mathrm{q}1} + r \cdot qV_{\mathrm{q}2} = 0 \, .
\end{equation*}
With the induced voltage $V_{\mathrm{b}0} = V_{\mathrm{b}1} = V_{\mathrm{b}2}$, the ratio, $r$, becomes $r = 1/2$. As indicated by the fundamental theorem of beam loading, any charge passing through a resonator therefore experiences half of its own induced voltage,
\begin{equation}
    V_\mathrm{b} = \frac{1}{2} V_{\mathrm{b}0} \, .
\end{equation}

\section{Passage of multiple charges through an RF cavity}

\begin{figure}[htb]
	\centering
	\includegraphics[width=0.6\linewidth]{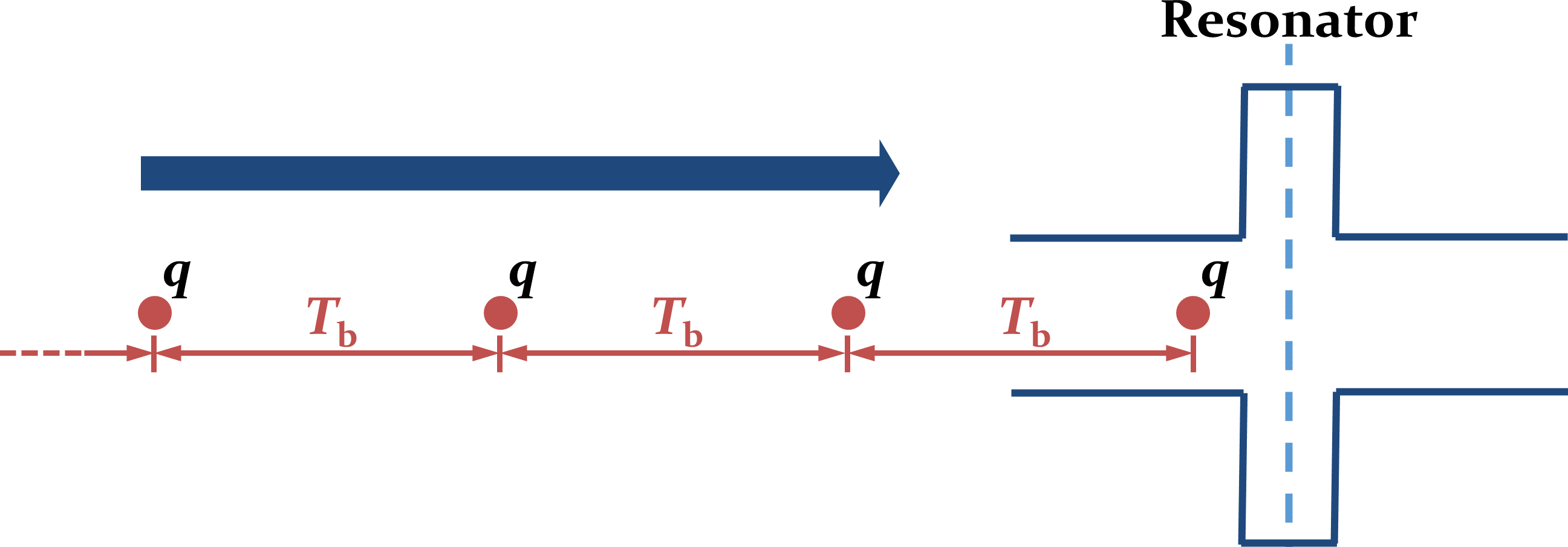}
	\caption{Multiple, equally spaced charges inducing voltage in a cavity.}
	\label{fig:MultiplePassagesVectorDiagramIllustration}
\end{figure}

A cumulative effect occurs when the resonator is excited by a train of charges. This is the most common case in particle accelerators as the charges are typically aggregated in bunches spaced by the RF period or an integer multiple of it. Since the RF frequency defining the bunch spacing does not necessarily correspond to the frequency of the resonance which is being excited, the more general case of an arbitrary spacing, $T_\mathrm{b}$, is assumed as illustrated in Fig.~\ref{fig:MultiplePassagesVectorDiagramIllustration}.
For simplicity, the charge of all bunches, $q$, is equal. In addition the resonator is driven by an RF amplifier. 

\begin{figure}[htb]
	\centering
    \begin{subfigure}{0.45\textwidth}
        \includegraphics[width=\textwidth]{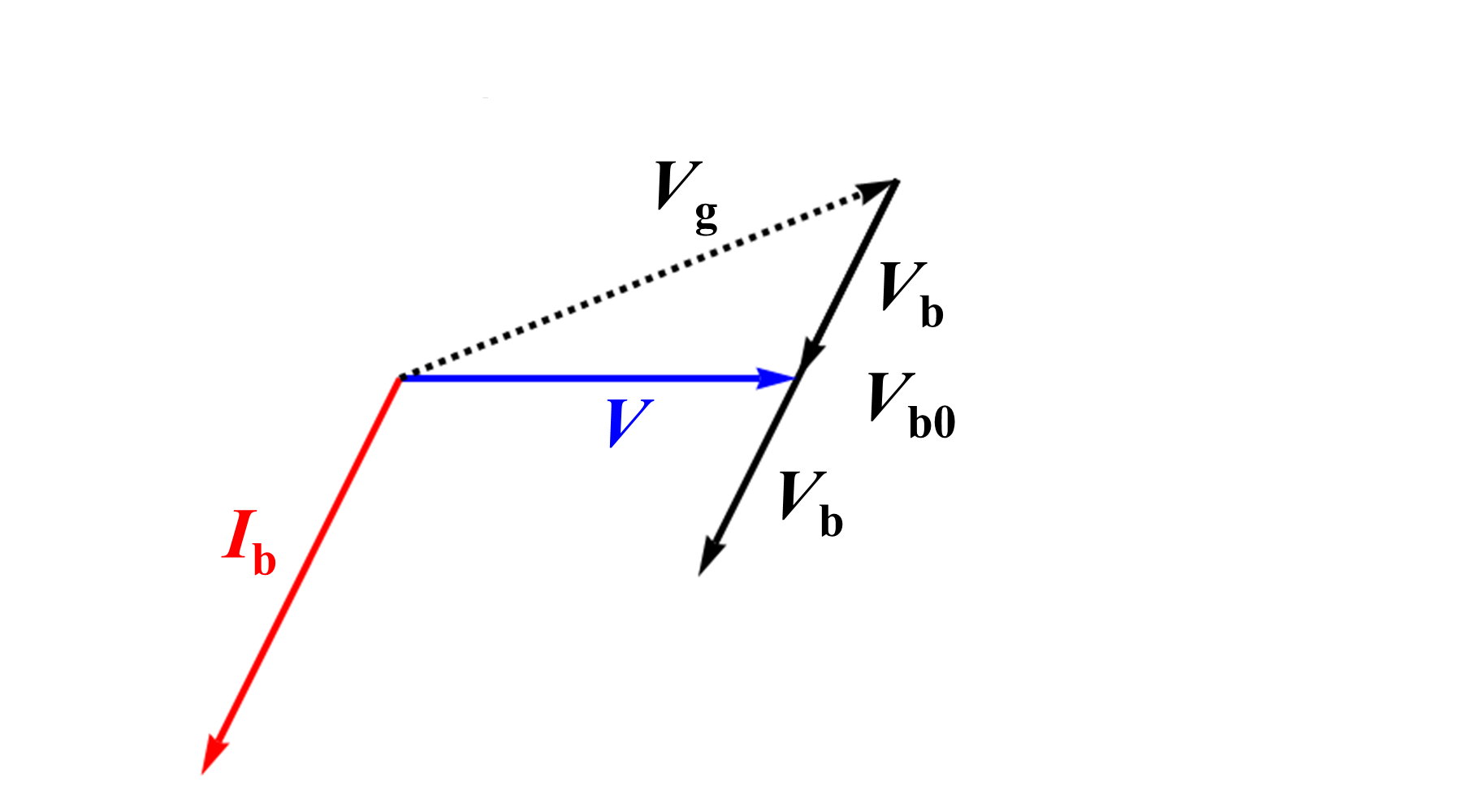}
        \caption{}
        \label{fig:MultiplePassagesvectorDiagrama}
    \end{subfigure}
    \begin{subfigure}{0.45\textwidth}
        \includegraphics[width=\textwidth]{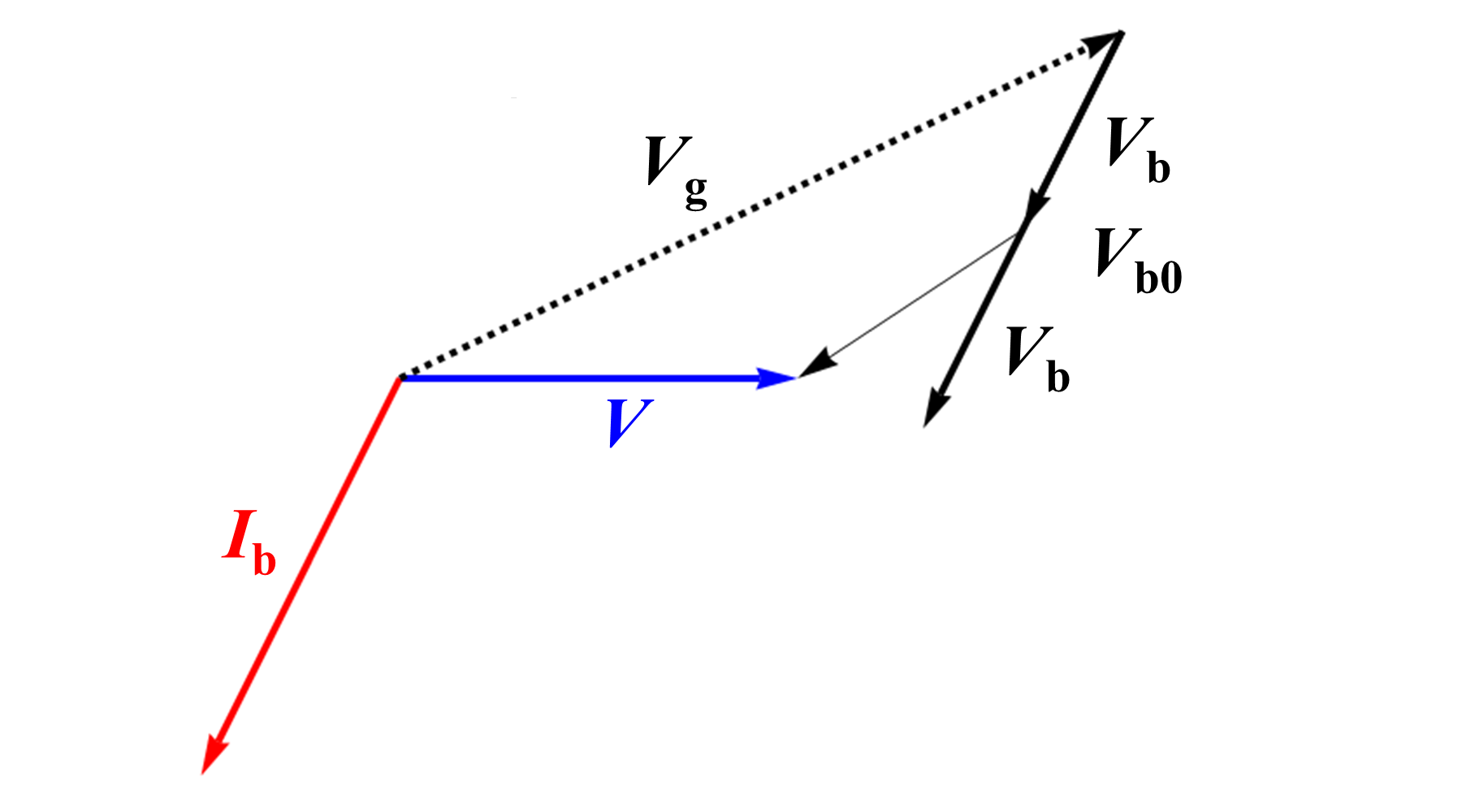}
        \caption{}
        \label{fig:MultiplePassagesvectorDiagramb}
    \end{subfigure}
    \begin{subfigure}{0.45\textwidth}
        \includegraphics[width=\textwidth]{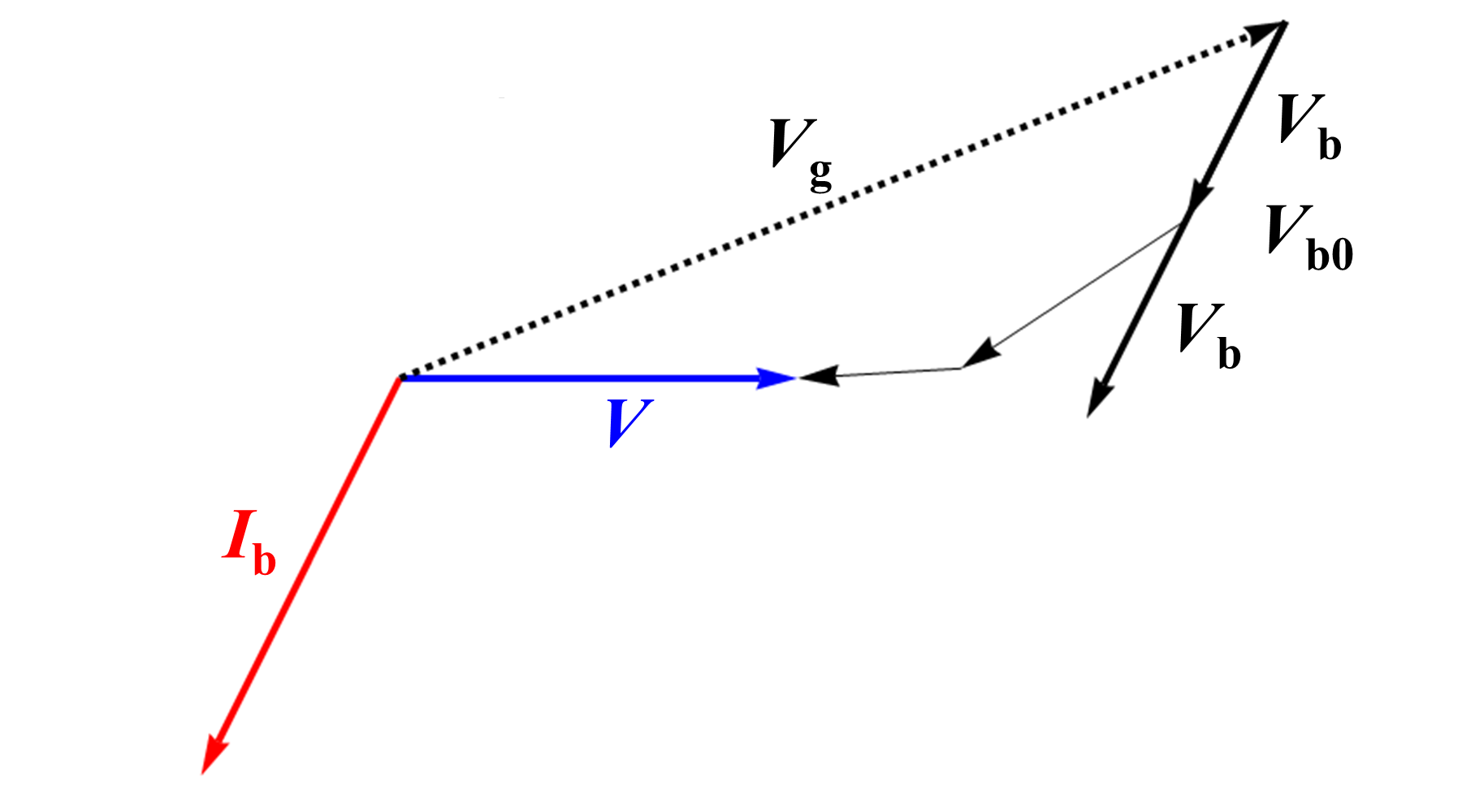}
        \caption{}
        \label{fig:MultiplePassagesvectorDiagramc}
    \end{subfigure}
    \begin{subfigure}{0.45\textwidth}
        \includegraphics[width=\textwidth]{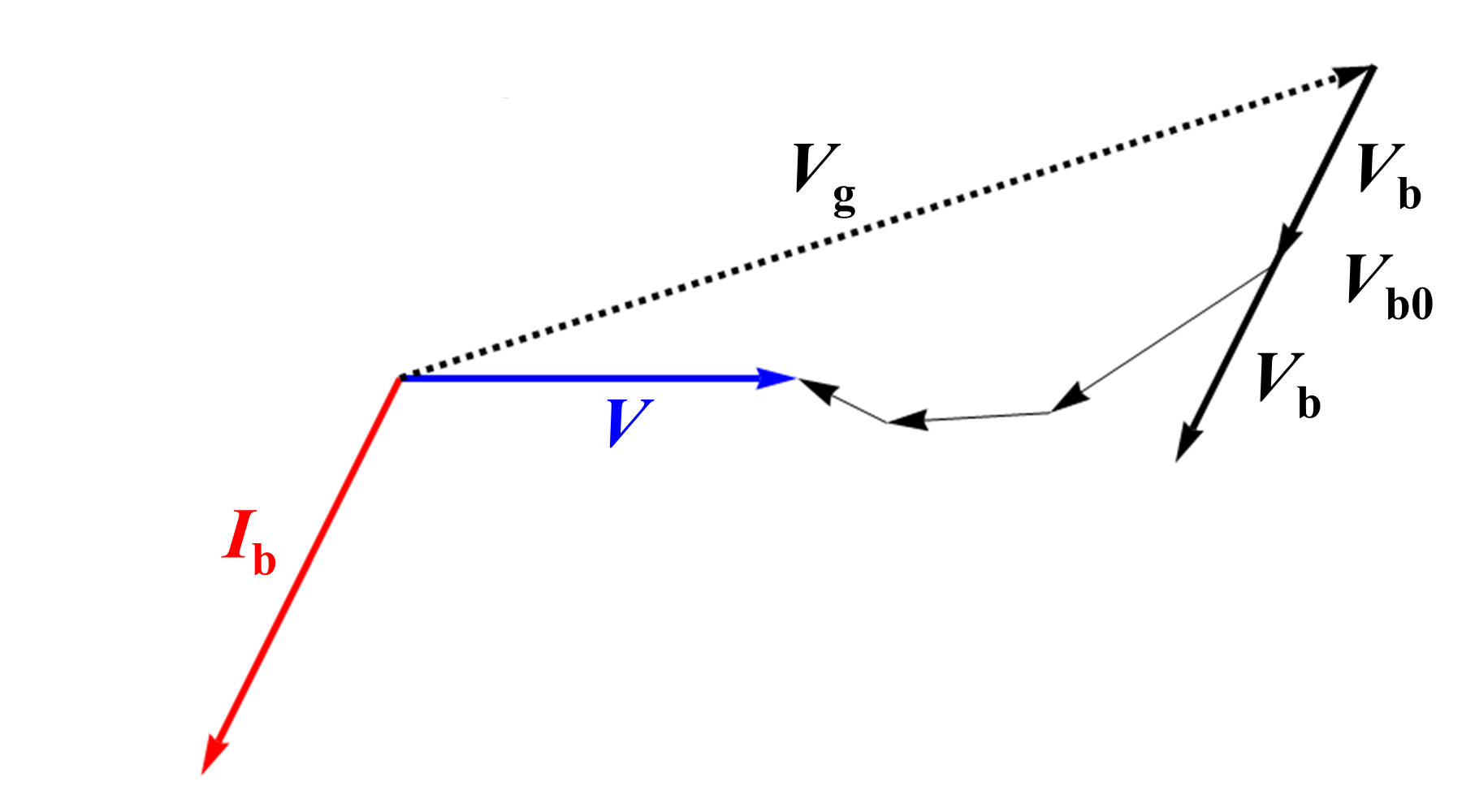}
        \caption{}
        \label{fig:MultiplePassagesvectorDiagramd}
    \end{subfigure}
    \begin{subfigure}{0.45\textwidth}
        \includegraphics[width=\textwidth]{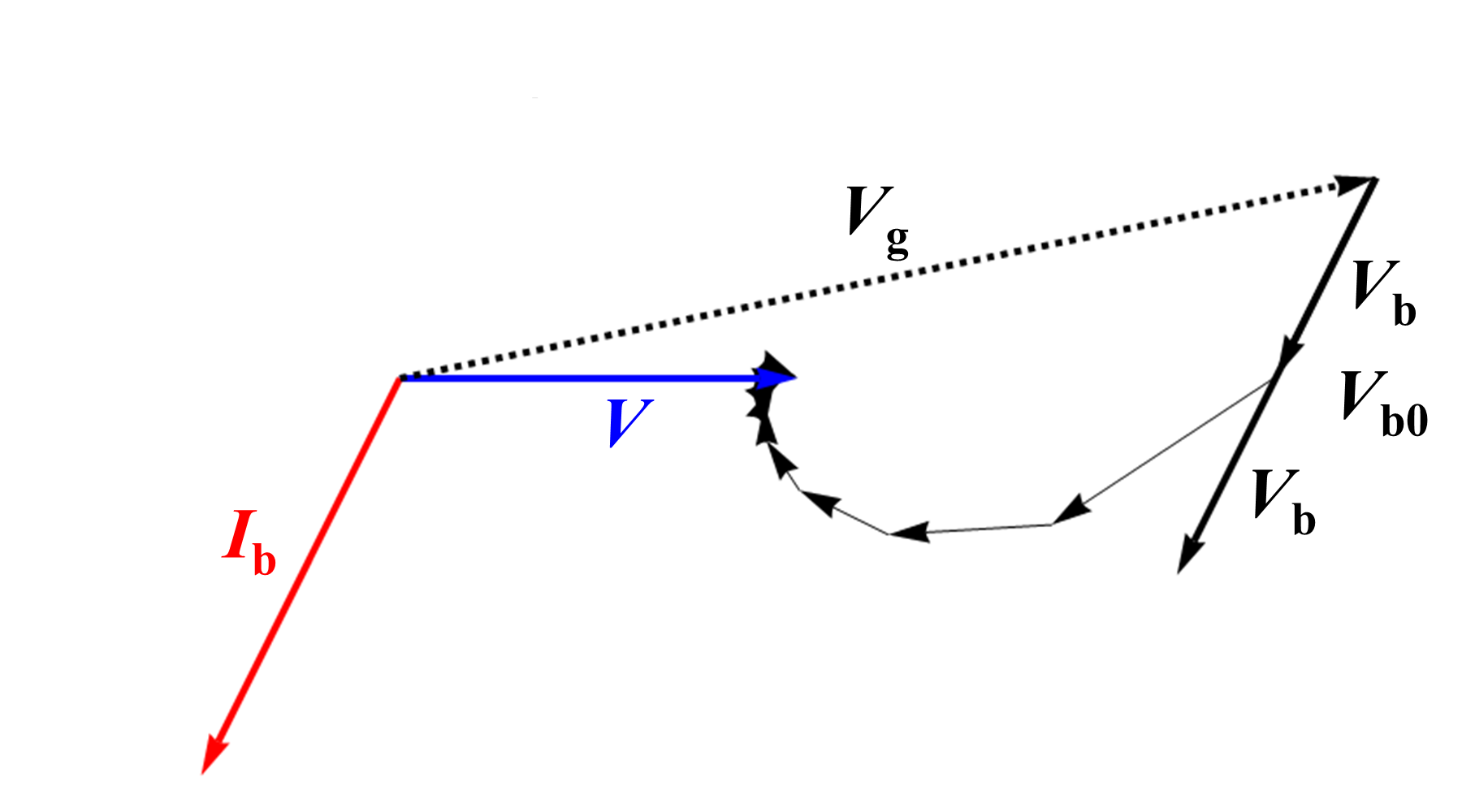}
        \caption{}
        \label{fig:MultiplePassagesvectorDiagrame}
    \end{subfigure}
    \begin{subfigure}{0.45\textwidth}
        \includegraphics[width=\textwidth]{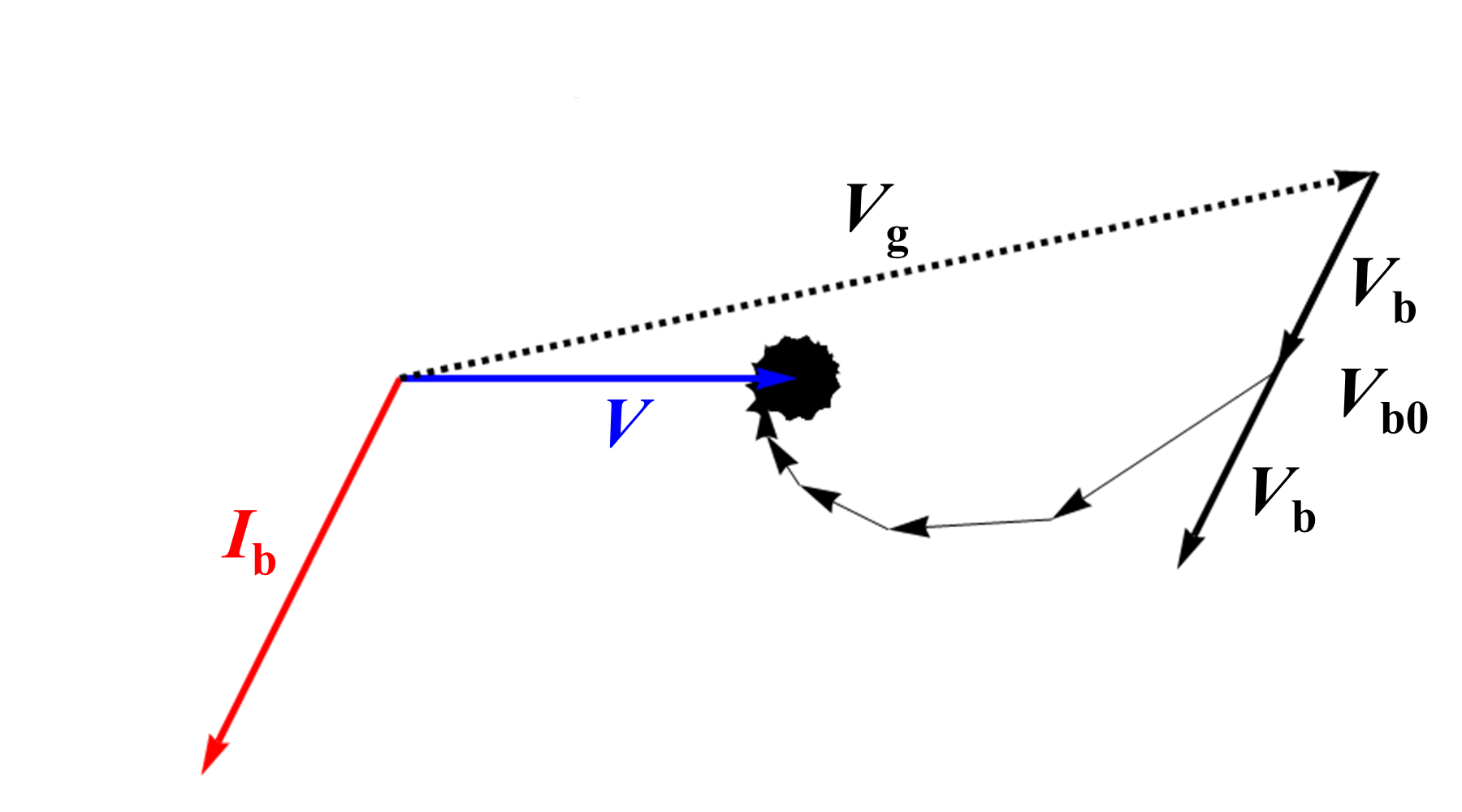}
        \caption{}
        \label{fig:MultiplePassagesvectorDiagramf}
    \end{subfigure}
	\caption{Vector diagram for one (a) and after multiple passages (b-f) of a train of equidistant charges (steady state situation).}
	\label{fig:MultiplePassagesvectorDiagram}
\end{figure}

Without the beam induced voltage the total cavity voltage would just be the generator voltage, $V_g$. Beam induced voltage, generator voltage and total cavity voltage are not in phase. Therefore, they are represented by vectors. Aiming for a real total voltage the voltage vector can be summed as developed in Fig.~\ref{fig:MultiplePassagesvectorDiagram}. 
Before the passage of the first bunch the voltage in the cavity is $\vec{V} = \vec{V}_\mathrm{g}$, and the vector diagram thereafter is shown in Fig.~\ref{fig:MultiplePassagesvectorDiagrama}. The total voltage experienced by the bunch becomes~\cite{wilson1974,wilson1978,wilson1982,boussard1987,boussard1995}
\begin{equation*}
    \vec{V} = \vec{V}_\mathrm{g} + \vec{V}_{\mathrm{b}} = \vec{V}_\mathrm{g} + \frac{1}{2} \vec{V}_{\mathrm{b}0} \, ,
\end{equation*}
due to the fundamental theorem of beam loading. The voltage in the cavity after the passage is $\vec{V} = \vec{V}_\mathrm{g} + \vec{V}_{\mathrm{b}0}$. When the second bunch arrives in the cavity, the beam induced voltage from the first one has partially decayed by a factor
\begin{equation*}
    e^{-\delta} \hspace{1em} \mathrm{with} \hspace{1em} \delta = \frac{T_\mathrm{b}}{T_\mathrm{f}} \, ,
\end{equation*}
where $T_\mathrm{f}$ is the voltage filling time ($T_\mathrm{f,V}$ in Section~\ref{sec:PassageParticleChargeThroughCavity}). Additionally, a phase advance must be introduced to take the phase advance between two bunches with respect to the RF period into account:
\begin{equation*}
    e^{i \Psi} \hspace{1em} \mathrm{with} \hspace{1em} \Psi = (\omega_0 - \omega) T_\mathrm{b}  \, .
\end{equation*}
Figure~\ref{fig:MultiplePassagesvectorDiagramb} sketches the vector diagram after the passage of the second bunch with a total voltage of
\begin{equation*}
    \vec{V} = \vec{V}_\mathrm{g} +\frac{1}{2} \vec{V}_\mathrm{b0} + \vec{V}_\mathrm{b0} e^{-\delta} e^{i \Psi} \, .
\end{equation*}
It is the sum of the generator voltage, half of the induced voltage from the second bunch and the rotated and shortened vector of the beam induced voltage of the first one.

This sequence can be continued to an arbitrary number of bunch passages resulting in a total voltage of
\begin{equation*}
    \vec{V} = \vec{V}_\mathrm{g} +\frac{1}{2} \vec{V}_\mathrm{b0} + \vec{V}_\mathrm{b0} \left( e^{-\delta} e^{i \Psi} + e^{-2\delta} e^{2 i \Psi} + \ldots \right) \, .
\end{equation*}
For an infinite train of bunches the factors of $\vec{V}_\mathrm{b0}$ converge according to 
\begin{equation*}
1 + e^{-\delta} e^{i \Psi} + e^{-2\delta} e^{2 i \Psi} + \ldots = \frac{1}{1-e^{-\delta}e^{i \Psi}}  \, ,
\end{equation*}
as illustrated in Fig.~\ref{fig:MultiplePassagesvectorDiagramf}.
The total beam induced component of the voltage in the resonator therefore becomes
\begin{equation}
\vec{V}_\mathrm{b} = \vec{V}_\mathrm{b0} \left( \frac{1}{1-e^{-\delta}e^{i \Psi}} - \frac{1}{2} \right) \, .
\label{eqn:generalBeamInducedVoltage}
\end{equation}

\subsection{Analysis of the general beam induced voltage}

To analyze the expression of Eq.~(\ref{eqn:generalBeamInducedVoltage}), it can be split in real and imaginary parts~\cite{wilson1974,wilson1978}
\begin{equation}
    V_\mathrm{b} = V_\mathrm{b0} \left[ F_1 (\delta, \Psi) + i F_2 (\delta, \Psi) \right]
    \label{eqn:voltageRealImaginaryDeltaPsi}
\end{equation}
with
\begin{eqnarray*}
F_1 (\delta, \Psi) & = & \frac{1-e^{-2\delta}}{2(1-2e^{-\delta} \cos \Psi + e^{-2\delta})} \\
F_2 (\delta, \Psi) & = & \frac{e^{-\delta} \sin \Psi}{1-2e^{-\delta} \cos \Psi + e^{-2\delta}} \, .
\end{eqnarray*}
However, the variables of normalized damping time, $\delta$, and bunch-by-bunch phase advance, $\Psi$, are not very practical, as they are not directly linked to design and configuration parameters of an RF system. They are hence replaced by the more relevant variables coupling coefficient $\beta$ and cavity tuning angle $\phi_\mathrm{c}$.

The coupling coefficient is defined as
\begin{equation}
    \beta = \frac{Q_0}{Q_L} - 1 \, ,
\end{equation}
where $Q_0$ and $Q_L$ are the unloaded and loaded quality factor of the cavity. The cavity tuning angle
\begin{equation*}
    \tan \phi_\mathrm{c} = 2 Q_\mathrm{L} \frac{\omega_0 - \omega}{\omega_0} = T_\mathrm{f} (\omega_0 - \omega)
\end{equation*}
describes the detuning of the cavity with respect to its bare resonance frequency, $\omega_0$. Following Eq.~(\ref{eqn:resonanceImpedanceInResonanceFrequencyAndGeometryFactor}) the loaded impedance of a detuned cavity becomes
\begin{equation}
    Z_\mathrm{L} (\omega) = \frac{R}{1+2iQ_\mathrm{L} \frac{\Delta \omega}{\omega_0}} = \frac{R}{1- i \tan \phi_\mathrm{c}} \, .
    \label{eqn:resonanceImpedanceInDetuning}
\end{equation}
With these relationships the previously used variables $\delta$ and $\Psi$ can be expressed as
\begin{eqnarray}
    \delta & = & \delta_0 (1+\beta) \nonumber \\ 
    \Psi & = & \delta_0 (1+\beta) \tan \phi_c \,
    \label{eqn:DeltaPsiToBetaTuning}
\end{eqnarray}
where $\delta_0$ represents the normalized damping time of the unloaded cavity
\begin{equation*}
    \delta_0 = \frac{T_\mathrm{b}}{T_{\mathrm{f}0}} \hspace{1em} \textrm{with its voltage filling time} \hspace{1em} T_{\mathrm{f}0} = \frac{2 Q_0}{\omega_0} \, .
\end{equation*}
With the variable transformation Eq.~(\ref{eqn:DeltaPsiToBetaTuning}) the general beam induced voltage Eq.~(\ref{eqn:voltageRealImaginaryDeltaPsi}) can be expressed in the form
\begin{equation}
    V_\mathrm{b} = I_\mathrm{b} R \delta_0 \left[ F_1 (\beta, \phi_c) + i F_2 (\beta, \phi_c) \right]
    \label{eqn:voltageRealImaginaryCouplingDetuning}
\end{equation}
with the real and imaginary coefficient functions
\begin{eqnarray}
F_1 (\beta, \phi_c) & = & \frac{1-e^{-2 \delta_0 (1+\beta)}}{2D} \label{eqn:realImaginaryCoefficientFunctionsBetaTuning} \\ \nonumber
F_2 (\beta, \phi_c) & = & \frac{e^{-\delta_0 (1+\beta)} \sin \left[ \delta_0 (1+\beta) \tan \phi_\mathrm{c} \right]}{D} \, ,
\end{eqnarray}
where
\begin{equation*}
D = 1 - 2 e^{-\delta_0 (1+\beta)} \cos \left[ \delta_0 (1+\beta) \tan \phi_\mathrm{c} \right] + e^{-2\delta_0 (1+\beta)} \, .
\end{equation*}
Because of its complexity, Eq.~(\ref{eqn:voltageRealImaginaryCouplingDetuning}) can only be studied numerically. Note that the beam induced voltage $V_\mathrm{b}$ has been replaced by $I_\mathrm{b} R$, where $I_\mathrm{b}$ is the spectral component of the beam current at the relevant revolution frequency harmonic, almost twice the average current for short bunches, and $R$ is again the~shunt impedance of the cavity.

However, for most applications using cavities with a high quality factor and tightly spaced bunch trains, the bunch distance, $T_\mathrm{b}$, is significantly smaller than the filling time, $T_{\mathrm{f}0}$, of the bare cavity such that $\delta_0 \simeq 0$. In this approximation all terms in numerator and denominator of Eq.~(\ref{eqn:realImaginaryCoefficientFunctionsBetaTuning}) can be developed to the second order. The detailed derivation is given for completeness in Appendix~\ref{sec:ApproximationRealImaginaryCoefficientFunctions}.

In this approximation of the time between bunches being much shorter than the filling time of the~cavity, the real and imaginary coefficient functions can be written as
\begin{eqnarray*}
F_1 (\beta, \phi_\mathrm{c}) & \simeq & \frac{1}{ \delta_0 (1+\beta) (\tan^2 \phi_\mathrm{c} + 1) } \\
F_2 (\beta, \phi_\mathrm{c}) & \simeq & \frac{ \tan \phi_\mathrm{c} }{ \delta_0 (1+\beta) (\tan^2 \phi_\mathrm{c} + 1) } \, .
\end{eqnarray*}
Reinserting them in Eq.~(\ref{eqn:voltageRealImaginaryCouplingDetuning}) results in the approximated beam induced voltage in a cavity due to the~continuous passage of bunches spaced by $T_\mathrm{b} = \delta_0 T_\mathrm{f0}$
\begin{eqnarray*}
V_\mathrm{b} & \simeq & I_\mathrm{b} R \delta_0 \left[ \frac{1}{ \delta_0 (1+\beta) (\tan^2 \phi_\mathrm{c} + 1) } + i \frac{ \tan \phi_\mathrm{c} }{ \delta_0 (1+\beta) (\tan^2 \phi_\mathrm{c} + 1) } \right] \nonumber \\
& = & \frac{ I_\mathrm{b} R }{ (1+\beta) (1 - i \tan \phi_\mathrm{c} ) } \, ,
\end{eqnarray*}
which significantly simplifies the general expressions Eqs.~(\ref{eqn:voltageRealImaginaryCouplingDetuning}) and (\ref{eqn:realImaginaryCoefficientFunctionsBetaTuning}). Combining with the impedance of the detuned cavity from Eq.~(\ref{eqn:resonanceImpedanceInDetuning}), the beam induced voltage can be written as 
\begin{equation}
    V_\mathrm{b} \simeq I_\mathrm{b} \frac{ Q_\mathrm{L} }{ Q_\mathrm{0} } Z_\mathrm{L} (\phi_\mathrm{c} ) \, ,
    \label{eqn:ohmsLawBeamLoading}
\end{equation}
which can be interpreted as Ohm's law for the loaded cavity impedance in steady state for the periodic passage of bunches. This most relevant case of steady state beam loading will be analyzed below.

\section{Steady state beam loading}

\begin{figure}[htb]
	\centering
	\includegraphics[width=0.6\linewidth]{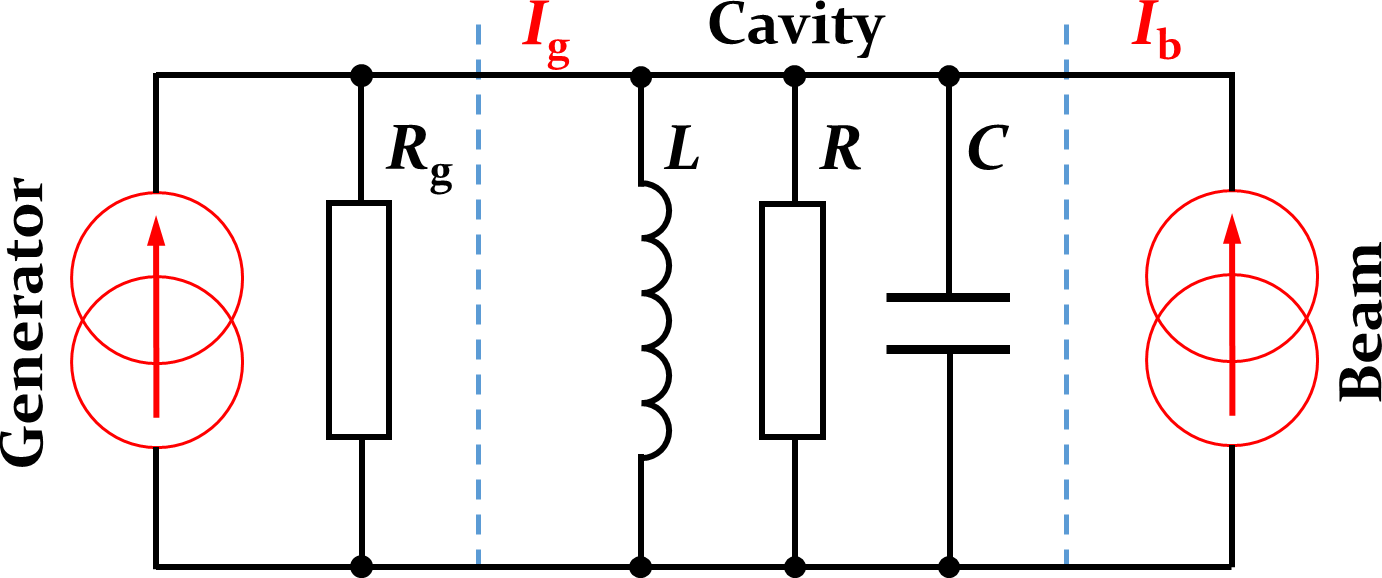}
	\caption{Simplified lumped element representation of one resonance of an RF cavity, including RF generator and beam.}
	\label{fig:SteadyStateBeamLoadingCircuitModel}
\end{figure}

The simple lumped element circuit diagram of one resonance of an RF cavity (Fig.~\ref{fig:LumpedElementCavityResonance}) can be extended to include also the RF generator and the beam both driving the cavity. They are represented by two current sources as sketched in Fig.~\ref{fig:SteadyStateBeamLoadingCircuitModel}.

The total current, $\vec{I}_\mathrm{t}$, defining the voltage in the cavity is given by the vector sum of generator current, $\vec{I}_\mathrm{g}$, from the RF amplifier and the RF beam current, $\vec{I}_\mathrm{b}$, at the cavity resonance frequency, hence
\begin{equation}
    \vec{I}_\mathrm{t} = \vec{I}_\mathrm{g} + \vec{I}_\mathrm{b} \, .
    \label{eqn:SteadyStateVectorSum}
\end{equation}
The RF power that must be provided by the generator is given by
\begin{equation*}
    P_\mathrm{g} = \frac{1}{2} \vec{V} \cdot \vec{I}_\mathrm{g} \, .
\end{equation*}

It is important to point out that the model of the generator has been simplified to the relevant minimum. Technically the adaptation between the output impedance of the RF power amplifier and the~cavity shunt impedance is performed with a capacitive or inductive transformation, input coupling system. Moreover, although the transformed generator output impedance, $R_\mathrm{g}$, loads the cavity and reduces its loaded quality factor due to the parallel arrangement, this lumped element does not exist as a physical resistor. The generator does not consume its own RF power in the output impedance, but the resistor $R_\mathrm{g}$ is required to model the ratio of current and voltage at the generator output.

\begin{figure}[htb]
	\centering
    \begin{subfigure}{0.45\textwidth}
        \includegraphics[width=\textwidth]{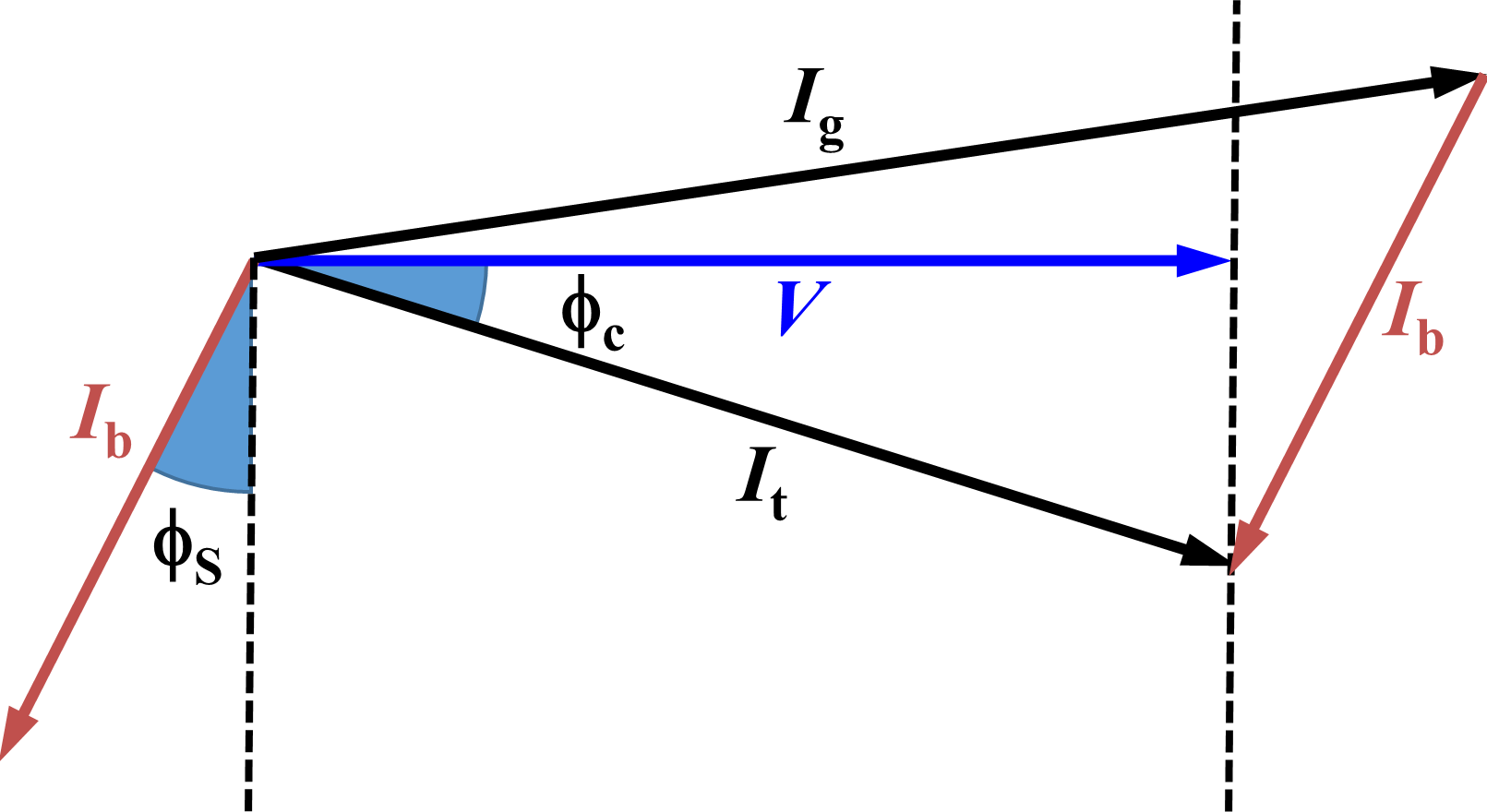}
        \caption{}
        \label{fig:SteadyStateVectorDiagrama}
    \end{subfigure}
    \begin{subfigure}{0.45\textwidth}
        \includegraphics[width=\textwidth]{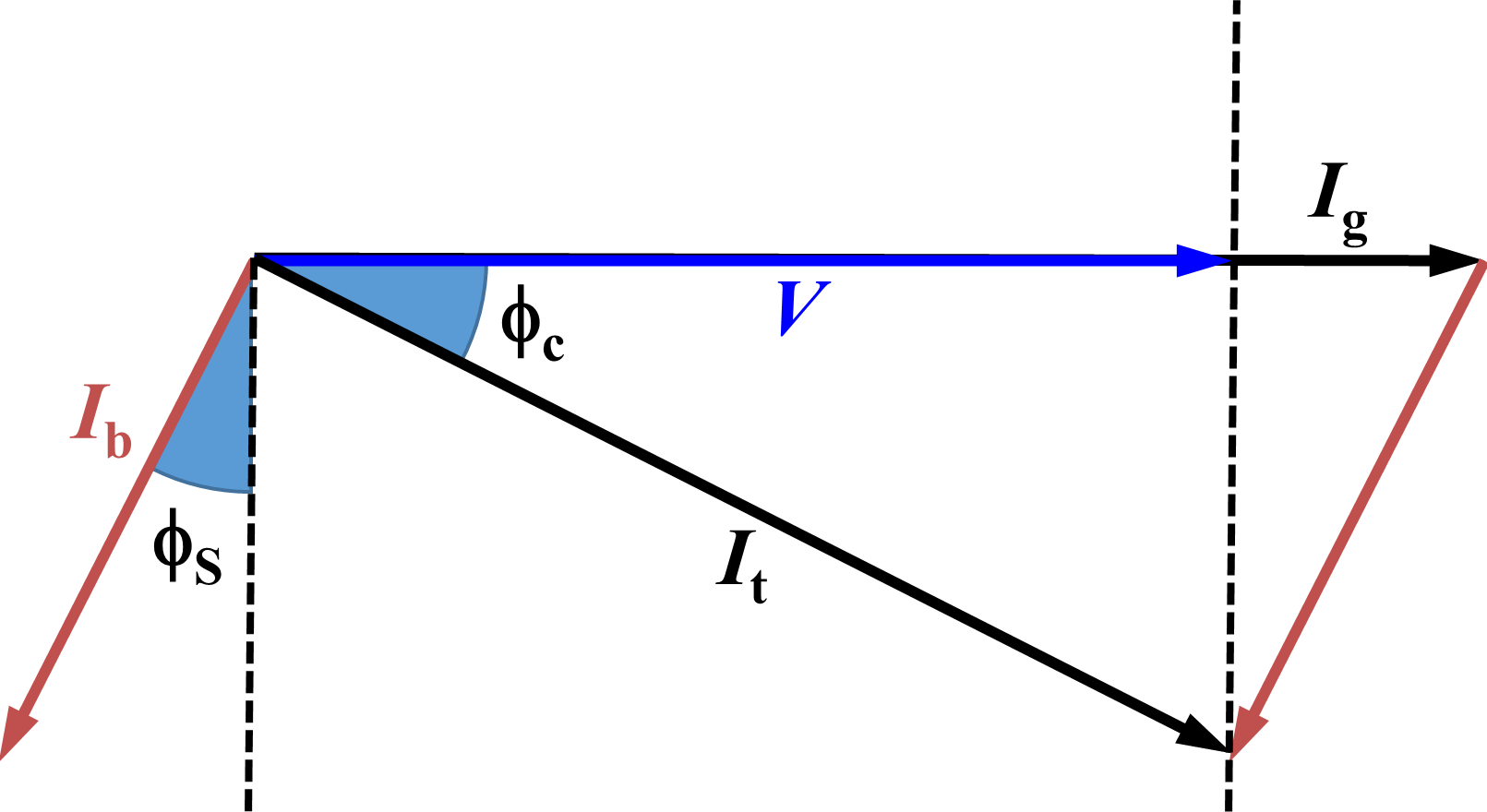}
        \caption{}
        \label{fig:SteadyStateVectorDiagramb}
    \end{subfigure}
	\caption{Vector diagrams for one and multiple passages of an equidistantly spaced train of charges.}
	\label{fig:SteadyStateVectorDiagram}
\end{figure}

\begin{figure}[htb]
	\centering
	\includegraphics[width=0.4\linewidth]{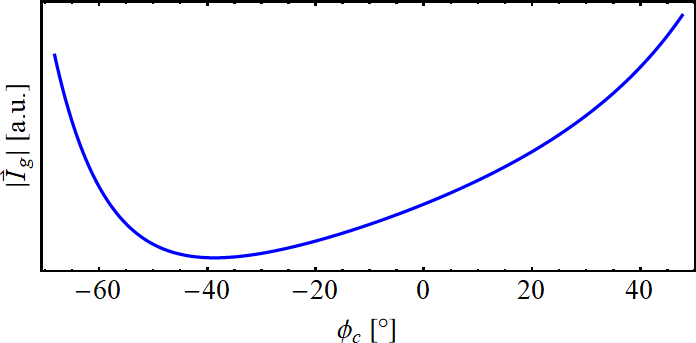}
	\caption{Absolute generator current, which is proportional to the RF power, $P_\mathrm{g}$, versus cavity detuning angle, $\phi_\mathrm{c}$.}
	\label{fig:BoussardSteadyStateOptimumDetuning_Ig}
\end{figure}

Figure~\ref{fig:SteadyStateVectorDiagram} illustrates the graphical solution of Eq.~(\ref{eqn:SteadyStateVectorSum}). To generate a well-controlled, real RF voltage at the cavity gap, $\vec{V}$ (blue) and corresponding current, the real part of the total current must align (Fig.~\ref{fig:SteadyStateVectorDiagram}, dashed vertical line). The angle $\phi_\mathrm{S}$ is the synchronous phase at which a particle gains exactly the nominal energy per turn.
Depending on the choice of the detuning angle, $\phi_\mathrm{c}$, multiple solutions lead to the intended RF voltage experienced by the beam. However, the power required by the generator, $P_\mathrm{g}$, varies. Figure~\ref{fig:BoussardSteadyStateOptimumDetuning_Ig} shows the absolute value of the generator current, which is proportional to the generator power, versus the detuning angle, $\phi_\mathrm{c}$.
The generator power is minimized when the generator current, $I_\mathrm{g}$, and the total voltage at the beam passage, $V$, are in phase. This condition is obtained for the detuning angle
\begin{eqnarray}
    \tan \phi_\mathrm{c} & =  & - \frac{I_\mathrm{b}}{V} \frac{R}{1+\beta} \cos \phi_\mathrm{S} \nonumber \\
    & = & - \frac{I_\mathrm{b}}{V} Q_\mathrm{L} \left( \frac{R}{Q_0} \right) \cos \phi_\mathrm{S}
    \label{eqn:optimumDetuningAngle}
\end{eqnarray}
and a coupling coefficient
\begin{eqnarray*}
    \beta & = & 1 + I_\mathrm{b} \frac{R}{V} \sin \phi_\mathrm{S} \, .
\end{eqnarray*}
Under these conditions, the minimum power delivered by the generator becomes~\cite{tuckmantel2005}
\begin{equation}
    P_\mathrm{g} = \underbrace{\frac{V^2}{2R}}_{\substack{\text{Resistive losses} \\ \text{in the cavity}}} + \underbrace{V I_\mathrm{b,DC} \sin \phi_\mathrm{S}}_{\substack{\text{Power delivered} \\ \text{to the beam}}} \, .
\label{eqn:optimumRFpower}
\end{equation}
The short bunch approximation has been applied to convert the beam current at the RF frequency, $I_\mathrm{b}$, to the average beam current, $I_\mathrm{b,DC}$ such that $I_\mathrm{b} \simeq 2 I_\mathrm{b,DC}$.

The detuning angle, $\phi_\mathrm{c}$, can also be expressed as a relative detuning with respect to the cavity resonance frequency, $\omega_0$, and Eq.~(\ref{eqn:optimumDetuningAngle}) can be written as
\begin{equation}
\frac{ \omega - \omega_0 }{\omega_0} = \frac{1}{2} \frac{I_\mathrm{b}}{V} \left( \frac{R}{Q_0} \right) \cos \phi_\mathrm{S} \, .
\label{eqn:optimumDetuningFrequency}
\end{equation}
At this detuning the combination of cavity and beam appears again as a resistive load to the generator. The~cavity alone is then tuned to a frequency different from an integer multiple of the revolution frequency.

In practice, the correct detuning for the case of steady state beam loading is straightforward to achieve. For moderate beam loading the tuning loop ensures that the RF power amplifier drives a resistive load. This can be achieved by measuring the relative phase between the cavity gap and forward power on the feeder line between amplifier and amplifier~\cite{gamp1992}. The latter can be replaced by the amplifier input signal when amplifier and cavity are directly connected. The phase error is amplified and applied to a tuner such that the amplifier drives a resistive load. This technique cannot work for strong beam loading or in case of superconducting cavities, when the gap voltage is mainly driven by the beam. The~normalized reactive power of the generator is a better observable for the cavity tuning~\cite{pedersen1985, boussard1988}. In all cases the tuning loop ensures that the generator current is minimized, which is equivalent to fulfilling Eq.~(\ref{eqn:optimumDetuningFrequency}).

\begin{figure}[htb]
	\centering
    \begin{subfigure}{0.4\textwidth}
        \includegraphics[width=\textwidth]{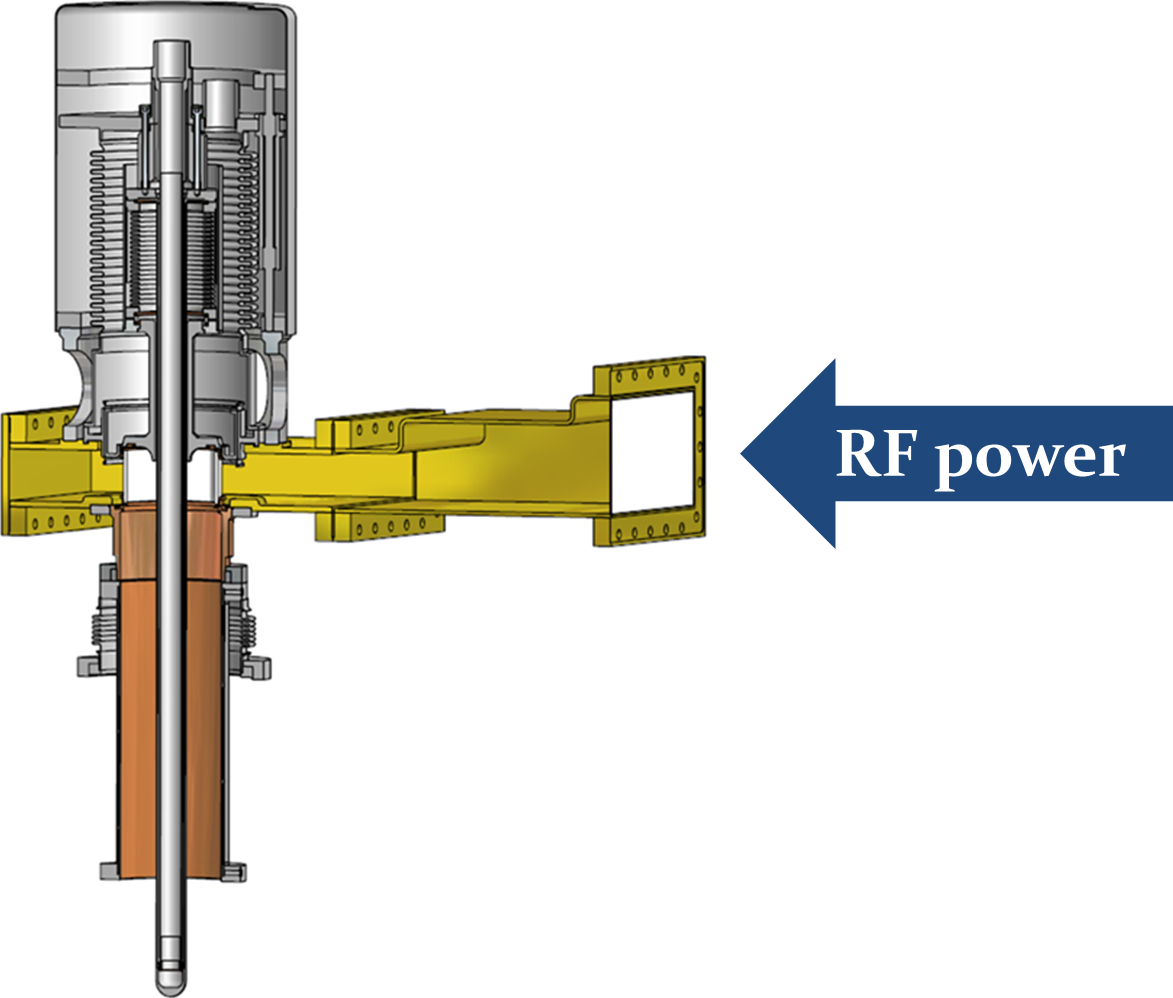}
        \caption{}
        \label{fig:LHCfundamentalPowerCouplera}
    \end{subfigure}
    \hspace{2em}
    \begin{subfigure}{0.4\textwidth}
        \includegraphics[width=\textwidth]{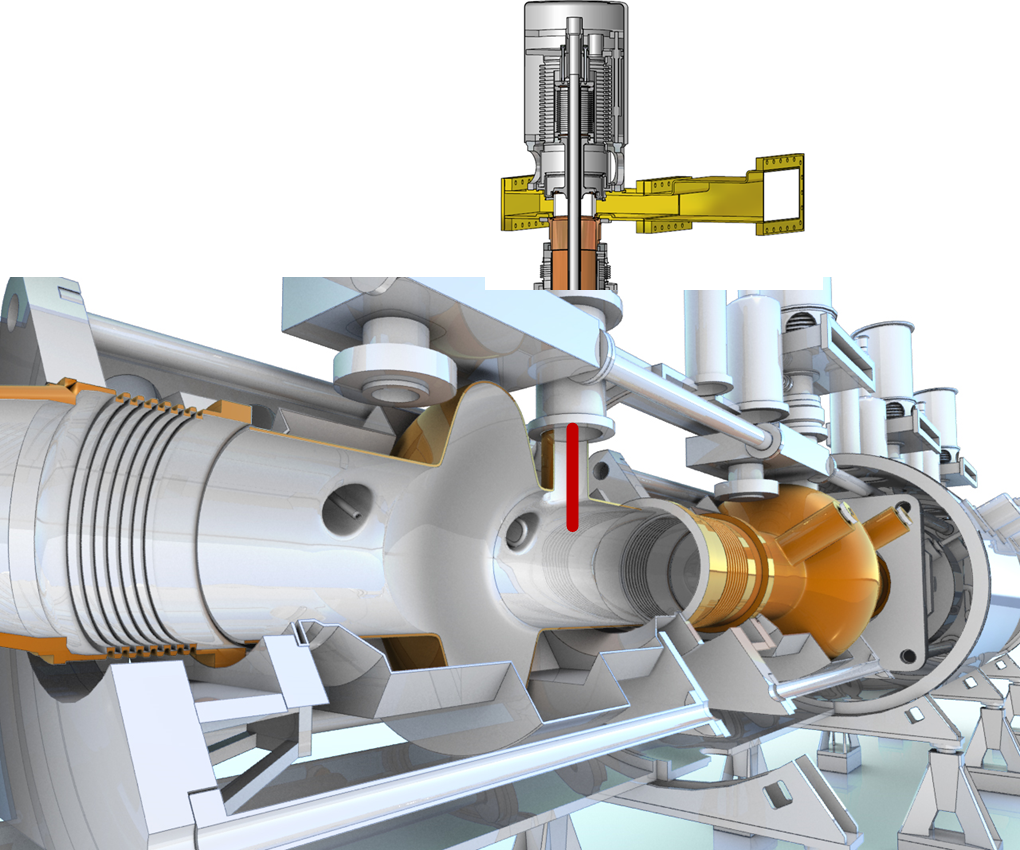}
        \caption{}
        \label{fig:LHCfundamentalPowerCouplerb}
    \end{subfigure}
	\caption{Fundamental power coupler of the $400\unsty{MHz}$ cavities in the Large Hadron Collider (LHC). An RF power of up to $300\unsty{kW}$ is fed into the waveguide (a). The field configuration is then changed to a coaxial mode such that the~power is transmitted to the RF cavity (b) via the electrical antenna formed by the inner conductor of the~coupler. Courtesy E. Montesinos.}
	\label{fig:LHCfundamentalPowerCoupler}
\end{figure}

The coupling coefficient, $\beta$, is mostly fixed by the design of the connection between the RF power amplifier and the cavity. The power coupler of the LHC $400\unsty{MHz}$ cavities is an exception. It allows to mechanically adjust the coupling coefficient, $\beta$~(Fig.~\ref{fig:LHCfundamentalPowerCoupler}).
The central conductor of the coaxial arrangement can be moved deeper into the RF structure to increase the coupling with the external impedance consisting of the feeder line, circulator and RF amplifier. With the increased coupling the loaded quality factor is reduced to about $2\cdot10^4$ according to
\begin{equation}
    Q_\mathrm{L} = Q_0 \frac{1}{1 + \beta} \, .
\end{equation}
In the LHC, such a reduction is put in place at injection to suppress transients when bunch trains are injected. During acceleration to the flat-top, the antenna is retracted to increase the quality factor by a~factor of three to about $6\cdot10^4$, favoring a maximum RF voltage for the available RF power in collision.

\begin{figure}[htb]
	\centering
    \begin{subfigure}{0.4\textwidth}
        \includegraphics[width=\textwidth]{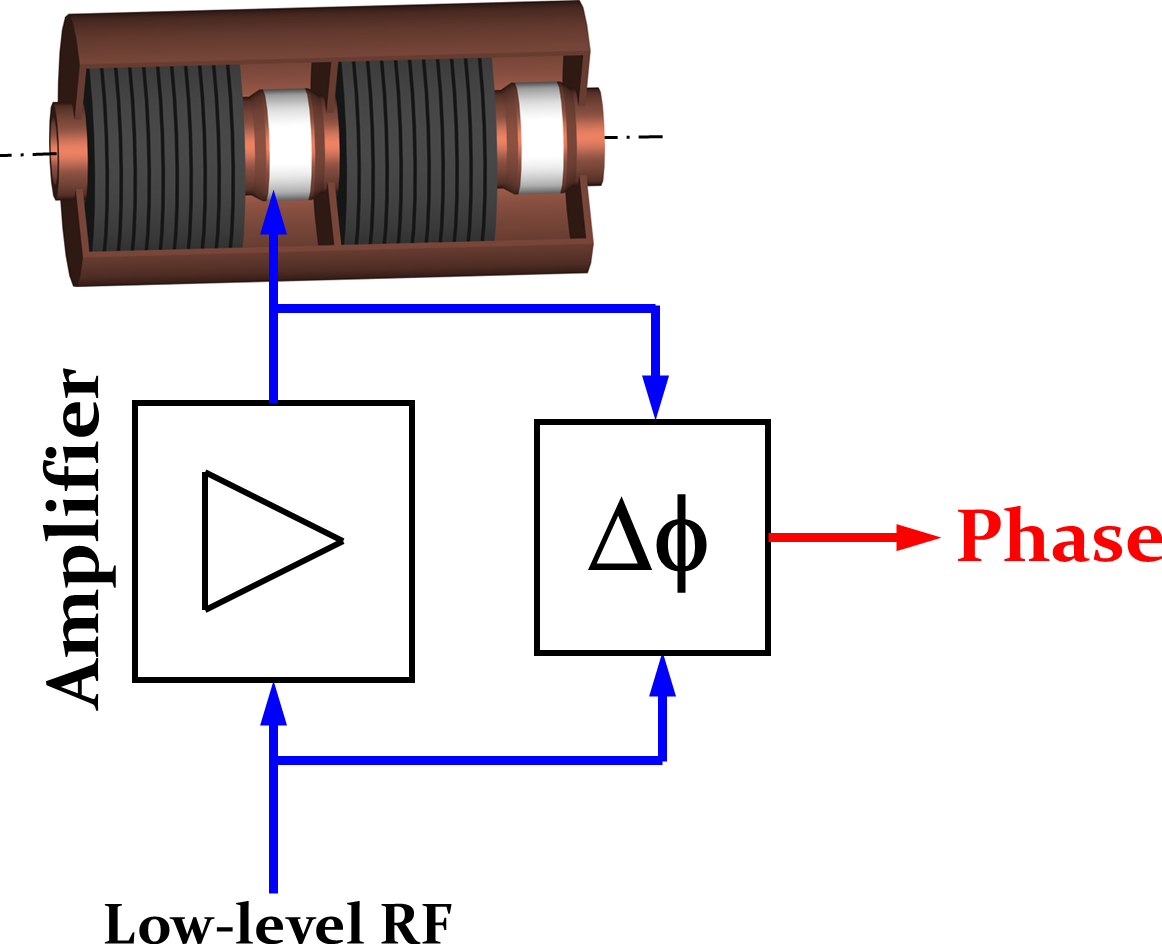}
        \caption{}
        \label{fig:beamCavityPhasePS10MHza}
    \end{subfigure} \hspace{2em}
    \begin{subfigure}{0.4\textwidth}
        \includegraphics[width=\textwidth]{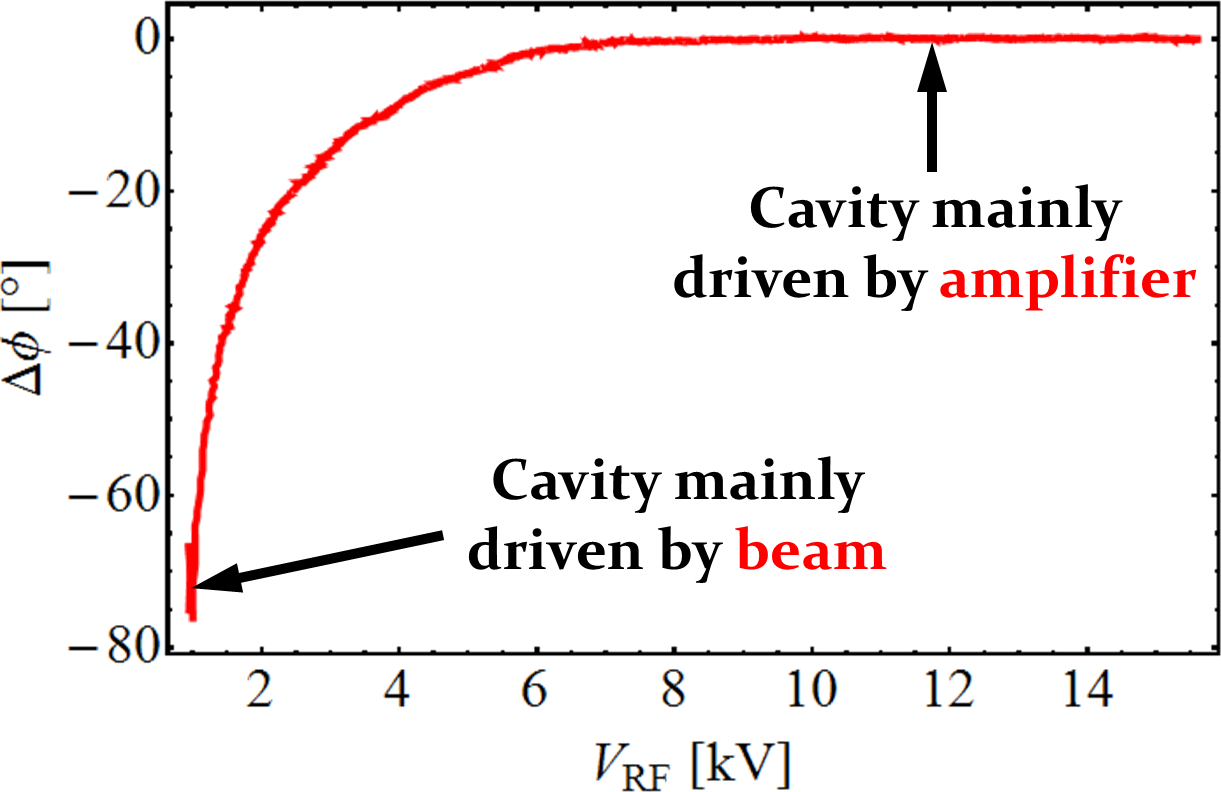}
        \caption{}
        \label{fig:beamCavityPhasePS10MHzb}
    \end{subfigure}
	\caption{Impact of the beam induced voltage on the RF phase in a main accelerating cavity in the CERN PS. The~setup (a) has been used to measure the phase at the cavity gap while scanning the total voltage (sum of two gaps) driven by the RF amplifier and with bunched beam (b).}  
	\label{fig:beamCavityPhasePS10MHz}
\end{figure}

The impact of steady state beam loading on the RF phase in the main accelerating cavities of the~CERN Proton Synchrotron (PS) is illustrated in Fig.~\ref{fig:beamCavityPhasePS10MHz}.
 At large RF voltage, the cavity phase is fully dominated by the amplifier. When reducing the voltage close to zero, the cavity is almost entirely driven by the beam, which leads to an important phase shift of the gap voltage.

\section{Filling patterns with gaps}
\label{sec:fillingPatternsWithGaps}

Most synchrotrons and storage rings cannot be operated with a regular filling pattern of equally spaced bunches (Fig.~\ref{fig:MultiplePassagesVectorDiagramIllustration}). In electron storage rings the negatively charged beam attracts positively charged ions from the rest gas. Due to the large mass ratio between electrons and ions, even a limited number of ions can drive the electron beam unstable. In hadron accelerators, gaps without bunches must be kept to avoid losing particles during the rise time of injection and extraction kickers.

\begin{figure}[htb]
	\centering
	\includegraphics[width=0.8\linewidth]{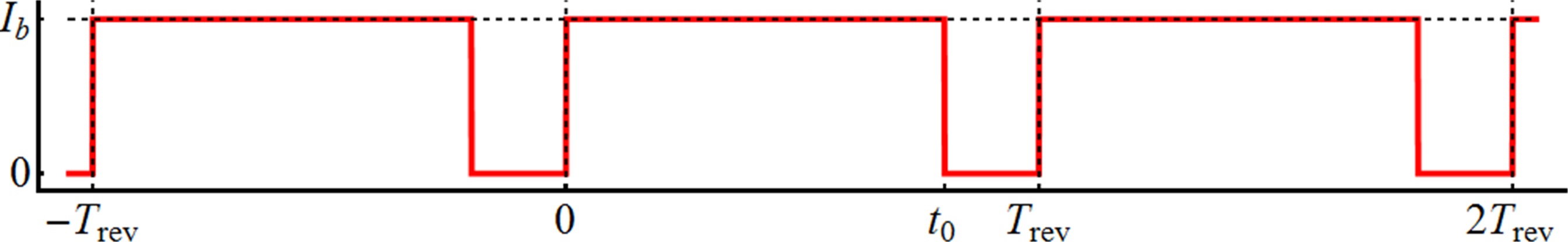}
	\caption{Time dependent local current around the ring for a simple filling pattern with one gap per turn.}
	\label{fig:FillingPatternWithGaps}
\end{figure}

Figure~\ref{fig:FillingPatternWithGaps} shows the most simple filling pattern with such a gap. 
To simplify the calculation, the~beam energy is assumed to be constant, corresponding to $\phi_\mathrm{S} = 0$. Furthermore the decay of the beam induced voltage between bunch passages is small with respect to the overall field in the cavity, $\delta_0 \simeq 0$. As in the steady state beam loading case the cavity must be detuned by an angular frequency, $\Delta\omega$, with respect to the integer harmonic of the revolution frequency, which causes a differential phase advance of~\cite{boussard1987,boussard1995}
\begin{equation*}
    d \phi_\mathrm{a} = \Delta \omega \, dt \, .
\end{equation*}
As expected, this phase advance is directly proportional to the detuning and the time it is applied.

\begin{figure}[htb]
	\centering
	\includegraphics[width=0.35\linewidth]{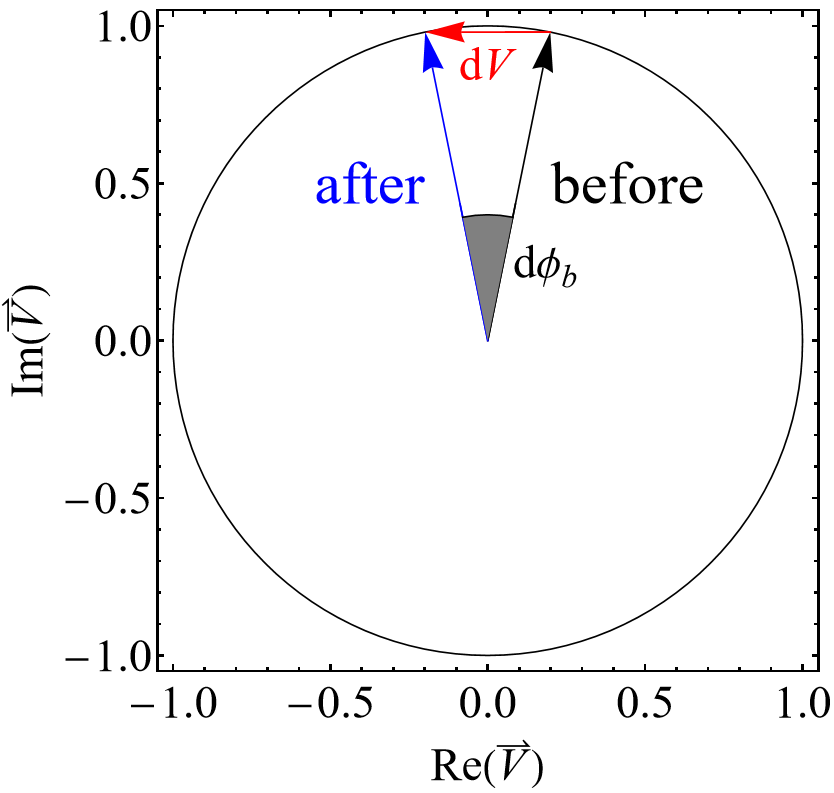}
	\caption{Phase change of voltage vector due to the beam induced voltage $dV$ at the instant of the bunch passage.}
	\label{fig:PhaseDueToVoltageChange}
\end{figure}

When a bunch passes through the cavity, the induced voltage can also be expressed in the form of a phase advance (Fig.~\ref{fig:PhaseDueToVoltageChange}):
\begin{equation*}
    d \phi_\mathrm{b} = \frac{1}{V} \, dV \, .
\end{equation*}
The differential voltage term, $dV$, can be obtained from the time derivative of the beam induced voltage Eq.~(\ref{eqn:beamInducedVoltageChargePassage}):
\begin{equation*}
    dV = \left( \frac{R}{Q} \right) \omega_0 I_\mathrm{b,DC}(t) \, dt = \frac{1}{2} \left( \frac{R}{Q} \right) \omega_0 I_\mathrm{b}(t) \, dt \, ,
\end{equation*}
where $I_\mathrm{b,DC}(t) = dq(t)/dt$ is the local average beam current and $I_\mathrm{b}(t)$ the local beam current component at the relevant harmonic. The factor of $1/2$ is of course only valid in the short bunch approximation.

Since the phase advances $d\phi_\mathrm{a}$ and $d\phi_\mathrm{b}$ are in opposite direction, the total phase advance due to cavity detuning and beam induced voltage can be written as
\begin{equation}
    d \phi = d\phi_\mathrm{a} - d\phi_\mathrm{b} = \left[ \Delta \omega - \frac{1}{2} \left( \frac{R}{Q} \right) \omega_0 I_\mathrm{b}(t) \right] \, dt \, .
    \label{eqn:partialFillingTotalPhaseAdvance}
\end{equation}
For reasons of periodicity, the integrated phase over one turn
\begin{equation*}
    \int_\mathrm{1\,turn} d\phi = 0
\end{equation*}
must vanish in circular accelerators to not accumulate any phase offset. Integrating the right side of Eq.~(\ref{eqn:partialFillingTotalPhaseAdvance}) and resolving for the average cavity detuning results in
\begin{equation}
    \Delta \omega = \frac{1}{2} \left( \frac{R}{Q} \right) \frac{\omega_0}{V} \frac{1}{T_\mathrm{rev}} \int_0^{T_\mathrm{rev}} I_\mathrm{b}(t) dt = \frac{1}{2} \left( \frac{R}{Q} \right) \frac{\omega_0}{V} \bar{I}_\mathrm{b} \, ,
    \label{eqn:partialFillingOptimalAverageDetuning}
\end{equation}
where $\bar{I}_\mathrm{b}$ is the beam current component at the RF frequency  (Fig.~\ref{fig:FillingPatternWithGaps}), averaged over the entire circumference. Equation~(\ref{eqn:partialFillingOptimalAverageDetuning}) represents the optimum average detuning of the RF cavities for a partially filled circumference. For a full ring, the averaged beam current $\bar{I}_\mathrm{b}$ is identical to $I_\mathrm{b}$ and Eq.~(\ref{eqn:partialFillingOptimalAverageDetuning}) simplifies to Eq.~(\ref{eqn:optimumDetuningFrequency}) for steady state beam loading.

\begin{figure}[htb]
	\centering
	\includegraphics[width=0.8\linewidth]{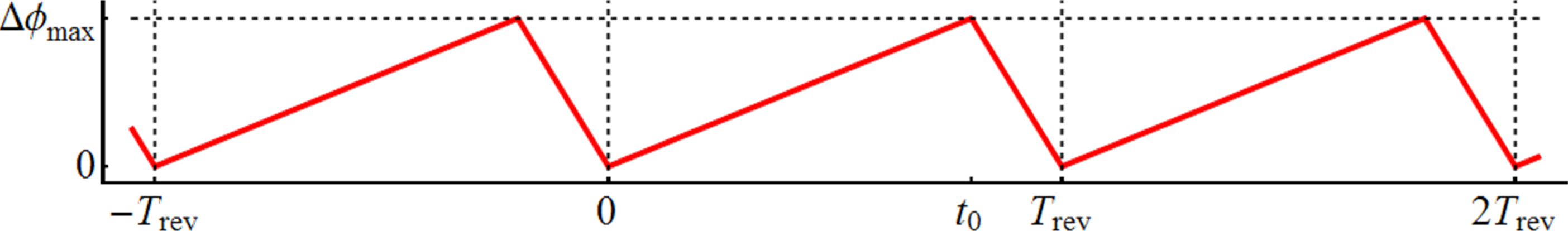}
	\caption{Total RF phase due to cavity detuning and beam induced voltage for the filling pattern shown in Fig.~\ref{fig:FillingPatternWithGaps}.}
	\label{fig:FillingPatternWithGapsPhaseModulation}
\end{figure}

Due to the partial filling the RF voltage is phase modulated along the circumference. Based on Eq.~(\ref{eqn:partialFillingOptimalAverageDetuning}) the phase deviation can be expressed as
\begin{equation}
    \phi(t) = \frac{1}{2} \left( \frac{R}{Q} \right) \frac{\omega_0}{V} \int_0^t \left[ \bar{I}_\mathrm{b} - I_\mathrm{b}(t') \right] \, dt' \, .
    \label{eqn:partialFillingPhaseVersusTime}
\end{equation}
For a beam section~(Fig.~\ref{fig:FillingPatternWithGaps}) with constant intensity, corresponding to $I_\mathrm{b}(t) = \mathrm{const.}$, the phase changes linearly and the maximum phase excursion becomes
\begin{equation}
    \Delta\phi_\mathrm{max} = \frac{1}{2} \left( \frac{R}{Q} \right) \frac{\omega_0}{V} \bar{I}_\mathrm{b} (T_\mathrm{rev} - t_0) \, ,
    \label{eqn:partialFillingMaximumPhaseExcursion}
\end{equation}
where $t_0$ represents the duration of the beam segment. Figure~\ref{fig:FillingPatternWithGapsPhaseModulation} illustrates this behavior derived by Eqs.~(\ref{eqn:partialFillingPhaseVersusTime}) and (\ref{eqn:partialFillingMaximumPhaseExcursion}).

\begin{figure}[htb]
	\centering
	\includegraphics[width=0.8\linewidth]{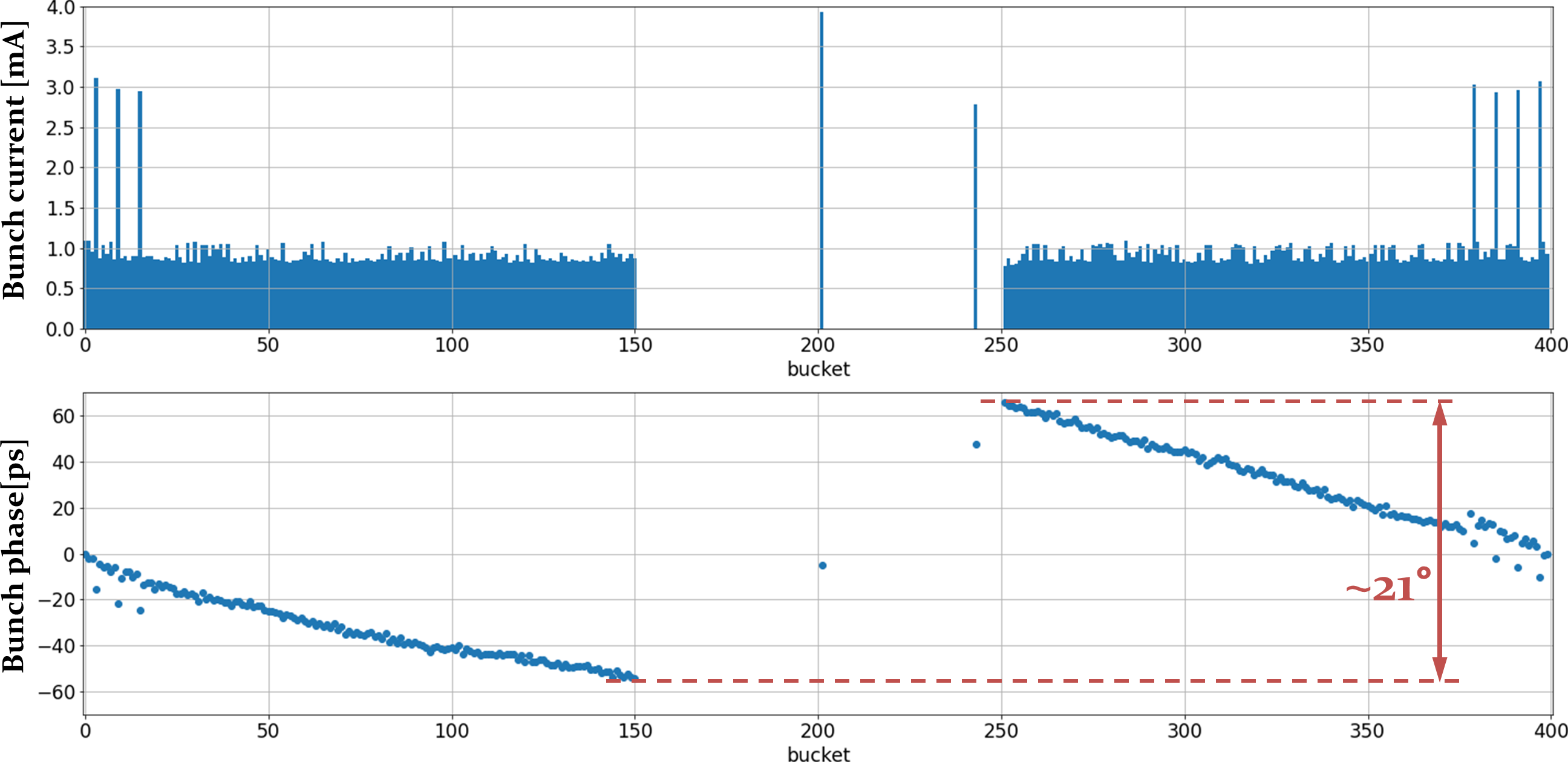}
	\caption{Filling pattern and bunch arrival time, equivalent to the RF phase, for the partially filled electron storage ring BESSY II in 2022. Courtesy of M. Ries, G. Rehm, A. Matveenko, G. Schiwietz, \textsl{et al.}}
	\label{fig:fillingPatternMeasuredBunchPhaseBESSYII}
\end{figure}

Many electron storage rings operate with such a partial filling scheme, and the predicted sawtooth-like pattern of the bunch phases can indeed be observed. Measuring bunch arrival time offset with respect to a reference RF clock~(Fig.~\ref{fig:fillingPatternMeasuredBunchPhaseBESSYII}) confirms the characteristic phase pattern. For obvious reasons, the part where the RF phase returns back during the gap cannot be observed due to the absence of bunches. The~peak-to-peak modulation of the bunch arrival time is as large as $21^{\circ}$ at the RF frequency of $500\unsty{MHz}$.

\begin{figure}[htb]
	\centering
	\includegraphics[width=0.4\linewidth]{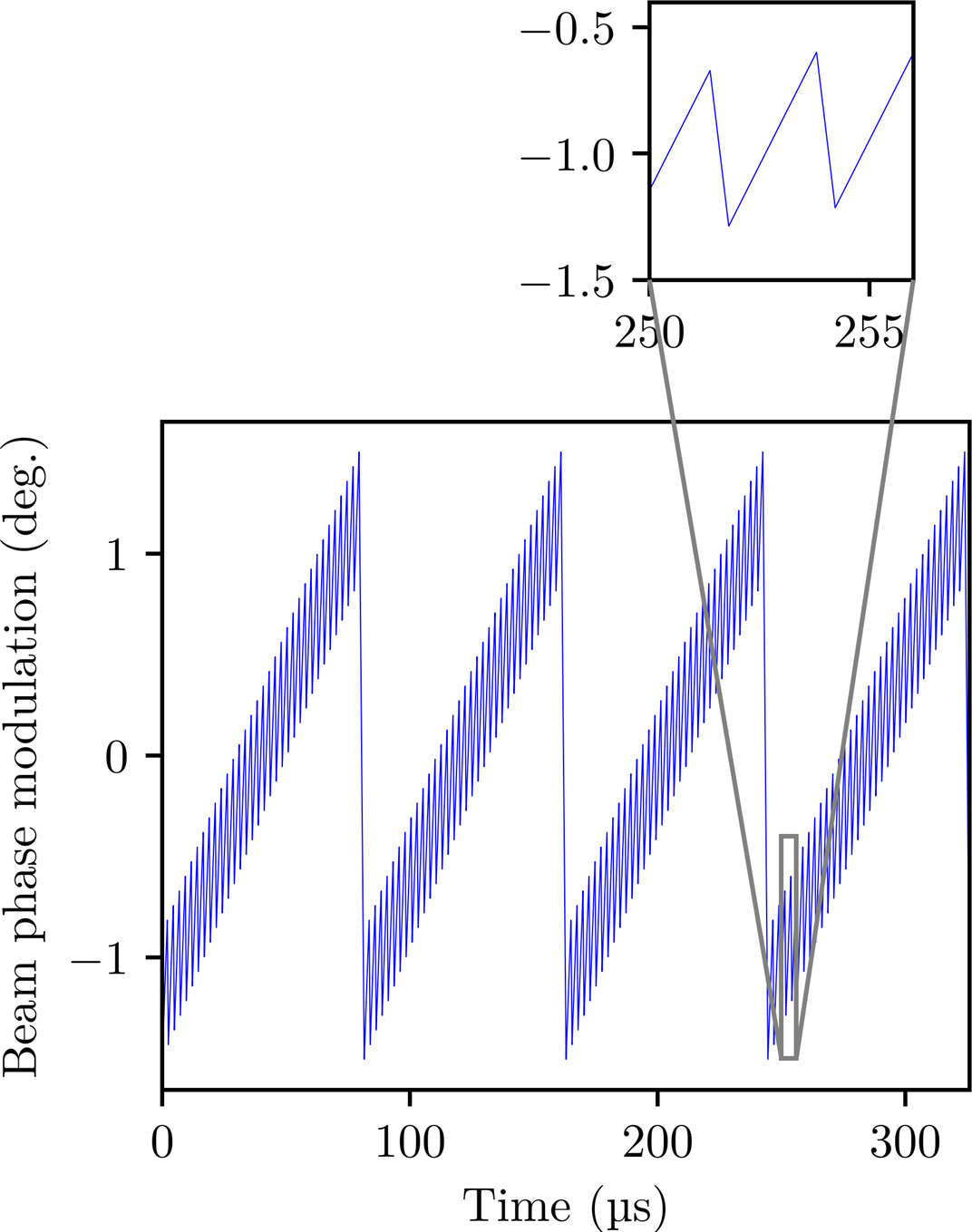}
	\caption{Bunch phase along the circumference for the proposed filling scheme of the FCC operated with protons. The four bigger gaps of about $1.5\unsty{\mu s}$ are required to trigger abort kickers. Each of the four trains of about 2600 bunches each is composed of 80-bunch batches with smaller gaps (insert)~\cite{karpov2019}.}
	\label{fig:PartialFillingFCC}
\end{figure}

Another example is the Future Circular Collider (FCC) when operated with protons. For machine protection reasons, four gaps of about $1.5\unsty{\mu s}$ duration are kept between long batches of about 2600~bunches. 
These define the main sawtooth modulation of the bunch phase with a peak-to-peak amplitude of about $3^{\circ}$, as shown in Fig.~\ref{fig:PartialFillingFCC}.
To limit the beam energy and protect the collider during the~transfer process, for the maximum number of charges per bunch, trains of not more than 80 bunches spaced by $25\unsty{ns}$ can be injected. These batches, spaced by shorter gaps of about $0.4\unsty{\mu s}$ in-between them, generate a sub-structure on the bunch phase modulation (Fig.~\ref{fig:PartialFillingFCC}, insert). To minimize the required RF power, the phase of the RF voltage in the accelerating cavities must be modulated to follow the beam phase, which corresponds to the full-detuning scheme to be introduced in Section~\ref{sec:FullDetuningBeamLoadingCompensationScheme}.

\subsection{Half-detuning beam loading compensation scheme}

\begin{figure}[htb]
	\centering
	\includegraphics[width=0.6\linewidth]{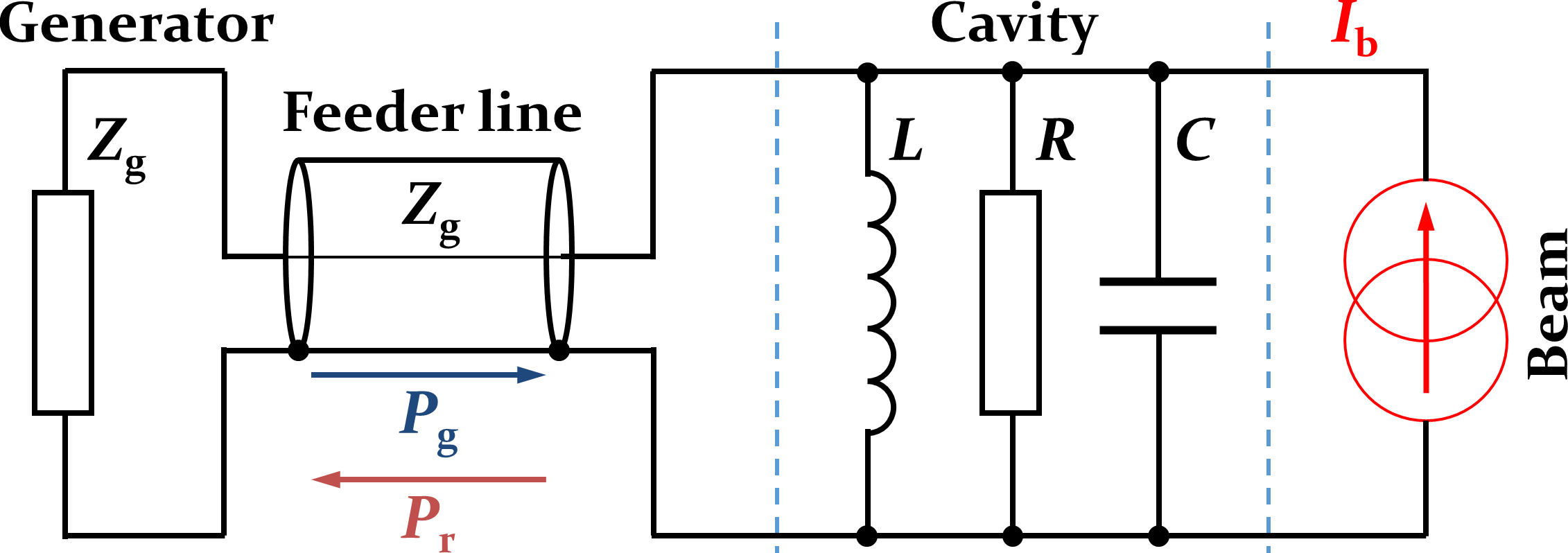}
	\caption{Simplified lumped element representation of one resonance of an RF cavity, including RF generator, interconnecting feeder line and beam~\cite{tuckmantel2011}.}
	\label{fig:HalfDetuningColliderRfSystem}
\end{figure}

In high-intensity colliders like LHC or FCC the RF system configuration is slightly different from the~configuration sketched in Fig.~\ref{fig:SteadyStateBeamLoadingCircuitModel}. Due to the physical size of the installation, an additional transmission line connects the power source to the RF cavity in the accelerator tunnel as illustrated in Fig.~\ref{fig:HalfDetuningColliderRfSystem}.
To protect the amplifier from the reflected power, $P_\mathrm{r}$, its output is usually connected to the feeder line through a circulator. An RF circulator is a non-reciprocal three-port device using ferrites to control the~direction of signal flow, allowing signals to move from one port to the next while isolating the other ports. It protects the amplifier output from reflected power. In the simplified setup sketched in Fig.~\ref{fig:HalfDetuningColliderRfSystem} the circulator is omitted, but the generator has the same source impedance, $Z_\mathrm{g}$, as the impedance of the feeder line, ensuring ideal termination at the source.

\begin{figure}[htb]
	\centering
	\includegraphics[width=0.4\linewidth]{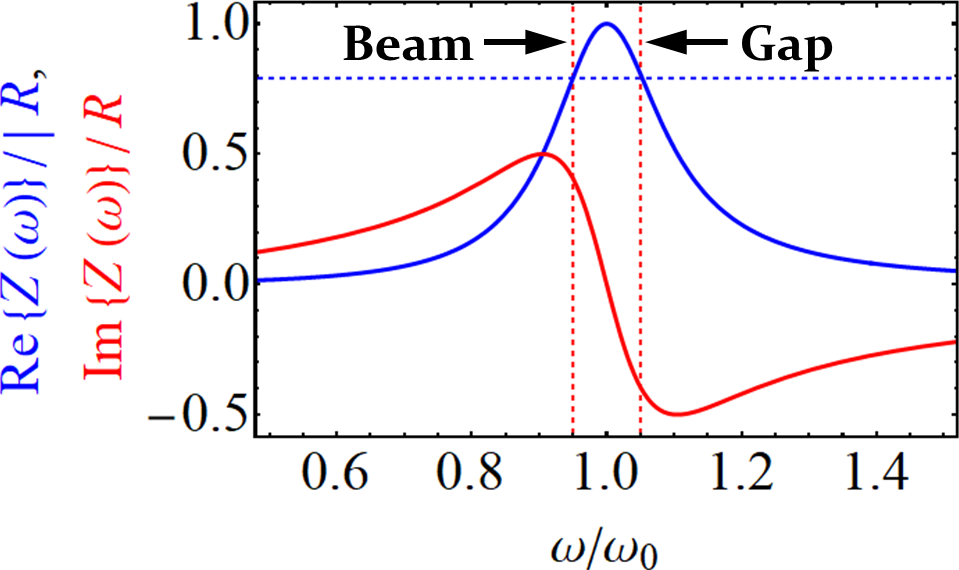}
	\caption{Cavity resonance curve in amplitude (blue) and phase (red). In the beam segment the resonance frequency of the cavity is too high with respect to the optimum detuning (left red dashed line), while the opposite is true during the gaps (right red dashed line).}
	\label{fig:HalfDetuningCavityImpedanceBeamLines}
\end{figure}

Assuming negligible energy loss per turn, $\phi_\mathrm{S} = \pi$, in the LHC for example during the operational mode of colliding beams, the optimum detuning of the RF cavities in the beam segment (Fig.~\ref{fig:FillingPatternWithGaps}) according to Eq.~(\ref{eqn:optimumDetuningFrequency}) would be
\begin{equation}
\frac{\Delta \omega}{\omega_0} = \frac{1}{\mathbf{2}} \frac{I_\mathrm{b}}{V} \left( \frac{R}{Q_0} \right) \, .
\end{equation}
However, it is obvious that during the empty gaps between the bunch trains no detuning would be needed at all, hence $\Delta \omega / \omega_0 = 0$. As a compromise that minimizes the average RF power, the cavity is only detuned by half the maximum value for the beam segment~\cite{boussard1991b,baudrenghien2007}, corresponding to
\begin{equation}
\frac{\Delta \omega}{\omega_0} = \frac{1}{\mathbf{4}} \frac{I_\mathrm{b}}{V} \left( \frac{R}{Q_0} \right) \, .
\end{equation}
As illustrated in Fig.~\ref{fig:HalfDetuningCavityImpedanceBeamLines}, in this configuration the cavity has the same frequency offset in beam and no-beam segments, just with the opposite sign. 
Besides transients, the RF power in the beam segment and during the gap is ideally the same. When applying the half-detuning scheme, the RF system must apply power to force bunches to equidistant spacing, to the center of their respective buckets. If small deviations of the bunch phase from the reference phase can be accepted, it is more power-efficient to let the bunch phase deviate than to enforce the ideal reference phase.

\subsection{Full-detuning beam loading compensation scheme}
\label{sec:FullDetuningBeamLoadingCompensationScheme}

For the full-detuning beam loading compensation scheme~\cite{boussard1991b,baudrenghien2012}, the bunches are not forced to equidistant spacing, but their phases correspond to their natural position with beam-induced voltage. Only the~absolute value of the RF voltage, $|\vec{V}|$, at the cavity gap is kept constant. The cavities are set in frequency to the optimum detuning
\begin{equation}
\frac{\Delta \omega}{\omega_0} = \frac{1}{\mathbf{2}} \frac{\bar{I}_\mathrm{b}}{V} \left( \frac{R}{Q_0} \right) \, ,
\end{equation}
where $\bar{I}_\mathrm{b}$ is the average beam current. In addition, the reference RF phase must be modulated in a way that corresponds to the bunch position variation along the beam, and in the empty region of the ring, the~RF phase must be brought back to the starting value applied for the first bunch. In this scheme the beam induced voltage is not counteracted anymore, but it becomes an integral part of the vector sum voltage experienced by the beam, minimizing the required RF power and transients. Ideally, the RF power again becomes the sum of losses in the cavity and the power delivered to the beam (Eq.~\ref{eqn:optimumRFpower}).

\begin{figure}[htb]
	\centering
	\includegraphics[width=\linewidth]{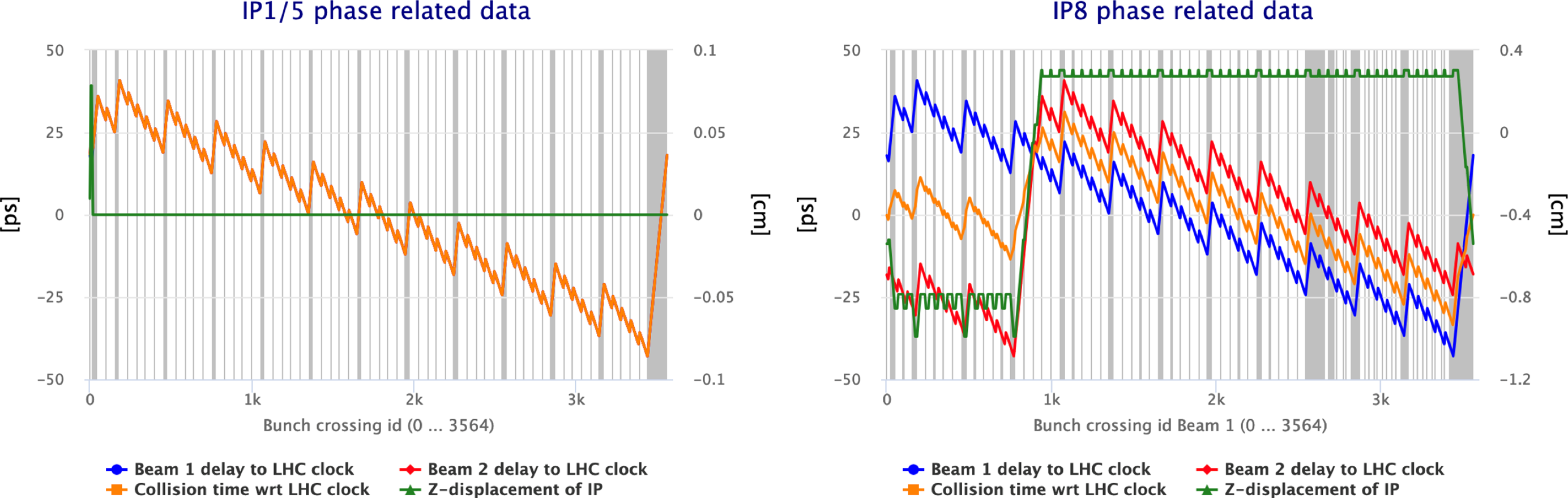}
	\caption{Impact of the full-detuning scheme on the collision time (blue) and the longitudinal displacement of the~center of collision (green) for a typical filling pattern in the LHC. At the main collision points, IP1/5 (left), the delay of both beams (blue and red) with respect to the reference clock is identical. Due to the asymmetry of the beam delays in IP8 (right), which is displaced by an azimuth of $\pi/4$ with respect to main interaction points, both collision time and longitudinal displacement of the collision center are modulated at the revolution frequency. Courtesy H.~Timk\'o (\url{https://lpc.web.cern.ch/schemeEditor.html}).}
	\label{fig:FullDetuningInterationPointMovement}
\end{figure}

As shown in Section~\ref{sec:fillingPatternsWithGaps}, this kind of full detuning leads to a sawtooth modulation of the collision time in a collider like the LHC. For asymmetric bunch patterns with respect to the interaction point, a longitudinal displacement of the center of collision (Fig.~\ref{fig:FullDetuningInterationPointMovement}) is an additional consequence.
If these side-effects are acceptable, the scheme provides maximum RF voltage at minimum generator power.

\section{Conclusion}

Beam loading changes the behavior of an RF system. Notably in high-intensity accelerators the contribution of the beam-induced voltage in a cavity becomes significant with respect to the one produced by the~power amplifier. In the most simple case of a full ring with equal bunch population around the~circumference, beam loading can be compensated by appropriate detuning of the RF cavity in combination with adapted coupling between amplifier and cavity. Optimum power flow from the RF amplifier to the~beam can be achieved in this configuration.

More evolved tuning schemes are required to counteract beam loading for realistic filling schemes with longitudinal gaps. While the half-detuning beam loading scheme keeps the average RF power constant in beam and no-beam segments, higher RF power and transient power spikes at the transition between them cannot be avoided. These are removed by phase modulation of the generator voltage at the~revolution frequency such that it follows the phase displacement of the bunches. This allows the~minimization of the required RF power at the price of slightly displaced bunches.

Beyond the scope of this introduction, the impact of beam loading on the stability of the RF system substantially changes when introducing beam-based feedback loops. This most relevant case has been extensively studied as well, for example in Refs.~\cite{pedersen1975,boussard1985, garoby1992, baudrenghien2000}, to keep control of the voltage in an RF cavity at highest beam intensities. 

\section*{Acknowledgments}

The author would like to thank Wolfgang H\"ofle, Andreas Jankowiak, Erk Jensen, Ivan Karpov, Danilo Quartullo, Markus Ries, Elena Shaposhnikova, Frank Tecker and Helga Timk\'o for discussions and material provided in preparation of this course. Thomas Bohl is acknowledged for his valuable corrections of the manuscript and numerous suggestions for improvements to the manuscript.

\clearpage

\appendix

\section{Approximation of real and imaginary coefficient functions}
\label{sec:ApproximationRealImaginaryCoefficientFunctions}

With the expansions 
\begin{eqnarray*}
e^{- \delta_0 (1+\beta)} & \simeq & 1 - \delta_0 (1+\beta) + \frac{1}{2} \delta_0^2 (1+\beta)^2 \\
e^{\delta_0 (1+\beta)} & \simeq & 1 + \delta_0 (1+\beta) + \frac{1}{2} \delta_0^2 (1+\beta)^2 \\
\cos \left[ \delta_0 (1+\beta) \tan \phi_\mathrm{c} \right] & \simeq &  1 - \frac{1}{2} \delta_0^2 (1+\beta)^2 \tan^2 \phi_\mathrm{c} \\
\sin \left[ \delta_0 (1+\beta) \tan \phi_\mathrm{c} \right] & \simeq &  \delta_0 (1+\beta) \tan \phi_\mathrm{c}
\end{eqnarray*}
the coefficient functions $F_1$ and $F_2$ can be approximated and simplified according to
\begin{eqnarray*}
F_1 & = & \frac{1-e^{-2 \delta_0 (1+\beta)}}{2 \{ 1 - 2 e^{-\delta_0 (1+\beta)} \cos \left[ \delta_0 (1+\beta) \tan \phi_\mathrm{c} \right] + e^{-2\delta_0 (1+\beta)} \}  } \nonumber \\
& = & \frac{ e^{\delta_0 (1+\beta)} - e^{-\delta_0 (1+\beta)}}{2 \{ e^{\delta_0 (1+\beta)} - 2 \cos \left[ \delta_0 (1+\beta) \tan \phi_\mathrm{c} \right] + e^{-\delta_0 (1+\beta)} \}  } \nonumber \\
& \simeq & \frac{ 1 + \delta_0 (1+\beta) + \frac{1}{2} \delta_0^2 (1+\beta)^2 - 1 + \delta_0 (1+\beta) - \frac{1}{2} \delta_0^2 (1+\beta)^2}{ 2 \{ 1 + \delta_0 (1+\beta) + \frac{1}{2} \delta_0^2 (1+\beta)^2 - 2 \left[ 1 - \frac{1}{2} \delta_0^2 (1+\beta)^2 \tan^2 \phi_\mathrm{c} \right] + 1 - \delta_0 (1+\beta) + \frac{1}{2} \delta_0^2 (1+\beta)^2 \} } \nonumber \\
& = & \frac{ 2 \delta_0 (1+\beta) }{ 2 \{ 2 + \delta_0^2 (1+\beta)^2 - 2 + \delta_0^2 (1+\beta)^2 \tan^2 \phi_\mathrm{c} \} } \nonumber \\
& = & \frac{ \delta_0 (1+\beta) }{ \delta_0^2 (1+\beta)^2 + \delta_0^2 (1+\beta)^2 \tan^2 \phi_\mathrm{c} } \nonumber \\
& = & \frac{1}{ \delta_0 (1+\beta) (\tan^2 \phi_\mathrm{c} + 1) } \nonumber \\
F_2 & = & \frac{ e^{-\delta_0 (1+\beta)} \sin \left[ \delta_0 (1+\beta) \tan \phi_\mathrm{c} \right] }{1 - 2 e^{-\delta_0 (1+\beta)} \cos \left[ \delta_0 (1+\beta) \tan \phi_\mathrm{c} \right] + e^{-2\delta_0 (1+\beta)} } \\
& = & \frac{ \sin \left[ \delta_0 (1+\beta) \tan \phi_\mathrm{c} \right] }{ e^{\delta_0 (1+\beta)} - 2 \cos \left[ \delta_0 (1+\beta) \tan \phi_\mathrm{c} \right] + e^{-\delta_0 (1+\beta)} } \\
& \simeq & \frac{ \delta_0 (1+\beta) \tan \phi_\mathrm{c} }{ 1 + \delta_0 (1+\beta) + \frac{1}{2} \delta_0^2 (1+\beta)^2 - 2 \left[ 1 - \frac{1}{2} \delta_0^2 (1+\beta)^2 \tan^2 \phi_\mathrm{c} \right] + 1 - \delta_0 (1+\beta) + \frac{1}{2} \delta_0^2 (1+\beta)^2 } \\
& = & \frac{ \delta_0 (1+\beta) \tan \phi_\mathrm{c} }{ 2 + \delta_0^2 (1+\beta)^2 - 2 + \delta_0^2 (1+\beta)^2 \tan^2 \phi_\mathrm{c} } \\
& = & \frac{ \delta_0 (1+\beta) \tan \phi_\mathrm{c} }{ \delta_0^2 (1+\beta)^2 + \delta_0^2 (1+\beta)^2 \tan^2 \phi_\mathrm{c} } \\
& = & \frac{ \tan \phi_\mathrm{c} }{ \delta_0 (1+\beta) (\tan^2 \phi_\mathrm{c} + 1) } \, .
\end{eqnarray*}

\end{document}